\documentclass[aps,prb,amsfonts,amsmath,amssymb,showpacs,floatfix,reprint,longbibliography,footinbib,superscriptaddress]{revtex4-2}

\usepackage{url}
\usepackage{bm}
\usepackage{graphicx}
\usepackage[percent]{overpic}
\usepackage{amsmath}
\usepackage{amstext}
\usepackage{amssymb}
\usepackage{amsfonts}
\usepackage{amsbsy}
\usepackage{verbatim}
\usepackage[dvipsnames]{xcolor}
\usepackage[colorlinks=true, urlcolor=blue, linkcolor=blue, citecolor=blue, pdftex]{hyperref}
\usepackage[capitalise]{cleveref}
\usepackage{multirow}
\usepackage{floatrow}
\usepackage{float}
\usepackage{tikz}
\usepackage{gensymb}
\usepackage{textcomp}
\usepackage{enumitem}
\usepackage[version=3]{mhchem}
\usepackage{afterpage}
\usepackage{pbox}
\usepackage{makecell}
\usepackage{dsfont}
\usepackage{siunitx}
\usepackage{stackengine,wasysym,scalerel}
\usepackage{latexsym}
\usepackage{cancel}
\usepackage{array, multirow, bigdelim, makecell, booktabs}
\usepackage[misc]{ifsym}
\usepackage{times}
\usepackage{scrextend}
\usepackage{footmisc}

\hypersetup{
    colorlinks,
    linkcolor={blue},
    citecolor={blue},
    urlcolor={blue}
}

\graphicspath{{../}{../figs/}}

\usepackage[normalem]{ulem}

\usepackage[breakable]{tcolorbox}
\usepackage{enumitem}

\begin{document} 

\title{
Ferrimagnetism from Kondo hybridization waves in the absence of geometric frustration
}

\author{Daniel Lozano-G\'omez}
\affiliation{Institut f\"ur Theoretische Physik and W\"urzburg-Dresden Cluster of Excellence ctd.qmat, Technische Universit\"at Dresden, 01062 Dresden, Germany}
\affiliation{Institut f\"ur Theoretische Physik, Goethe-Universit\"at Frankfurt, 60438 Frankfurt am Main, Germany}

\author{Matthias Vojta}
\affiliation{Institut f\"ur Theoretische Physik and W\"urzburg-Dresden Cluster of Excellence ctd.qmat, Technische Universit\"at Dresden, 01062 Dresden, Germany}

\date{\today}
\begin{abstract}
Two-band models of Kondo lattices display a plethora of different ordering phenomena, including magnetism, charge order, and superconductivity. A particularly interesting class of density-wave order can be driven by modulations in Kondo screening or, equivalently, in band hybridization. While partial Kondo screening has been previously discussed as arising from geometric frustration, here we show that it can also occur in a frustration-free setting. We study a square-lattice Kondo-Heisenberg model using a suitable parton mean-field theory, and we find that the competition between antiferrmagnetism and Kondo screening can induce an antiferromagnetic heavy-fermion metal with sublattice-modulated Kondo screening, which renders the state ferrimagnetic. This ferrimagnetic hybridization-wave phase exists both at and away from particle--hole symmetry, in the latter case being accompanied by a secondary charge density wave.
\end{abstract}
\maketitle


\section{Introduction}

Heavy-fermion models and materials constitute a prime arena for non-trivial metallic and insulating phases, with novel forms of both order and disorder \cite{stewart_rmp,hvl_rmp,wirth16}. The competing tendencies of Kondo screening and magnetic order, the latter driven by direct exchange or RKKY interactions, have been discussed early on \cite{doniach77} and give rise to interesting quantum phase transitions \cite{coleman_die,hvl_rmp,wirth16} as well as superconductivity emerging from magnetic fluctuations \cite{mathur98,pfleiderer09}. The landscape becomes even richer with geometric frustration taken into account \cite{si_global,coleman_global,vojta_global}, with exotic forms of symmetry-breaking order and topological non-Fermi-liquid metals \cite{senthil03} and superconductors \cite{coleman22,bunney25} being fascinating examples.

The phenomenon of partial or modulated Kondo screening has appeared in different contexts in the past:
Site-selective screening has been argued to result from geometric frustration, i.e., frustration in a local-moment lattice can be relieved by removing a fraction of magnetic sites via Kondo screening \cite{lacroix96,lacroix97,ballou98,motome10}; this has been proposed as an explanation for the partial antiferromagnetic order seen in CePdAl \cite{doenni96,lucas17} and UNi$_4$B \cite{mentink94}. A related state, with short-period screening modulation, has been shown to arise in a Kondo-lattice model from competing ferromagnetic and antiferromagnetic RKKY interactions \cite{peters17}. Frustration is also at the heart of hybridization waves which can occur near Kondo-breakdown transitions \cite{paul08,pepin08,drechsler25,consoli26} where the bandstructures of conduction electrons and spinons determine the Kondo modulations. Conceptually related is the proposal for an incommensurate hybridization wave driven by Fermi-surface geometry as a candidate for the so-called hidden-order state in URu$_2$Si$_2$ \cite{dubi11}.
Away from particle--hole symmetry, it has been emphasized that modulated Kondo screening is accompanied by a modulated charge density (or valence) which is important for the energetics \cite{dash25,drechsler25}. 
Very recently, a Kondo hybridization wave has been detected in scanning-tunneling-microscopy (STM) experiments on the heavy-fermion superconductor UTe$_2$ \cite{yu26} whose precise origin is not known.

\begin{figure}[th!]
   \centering\begin{overpic}[width=\columnwidth]{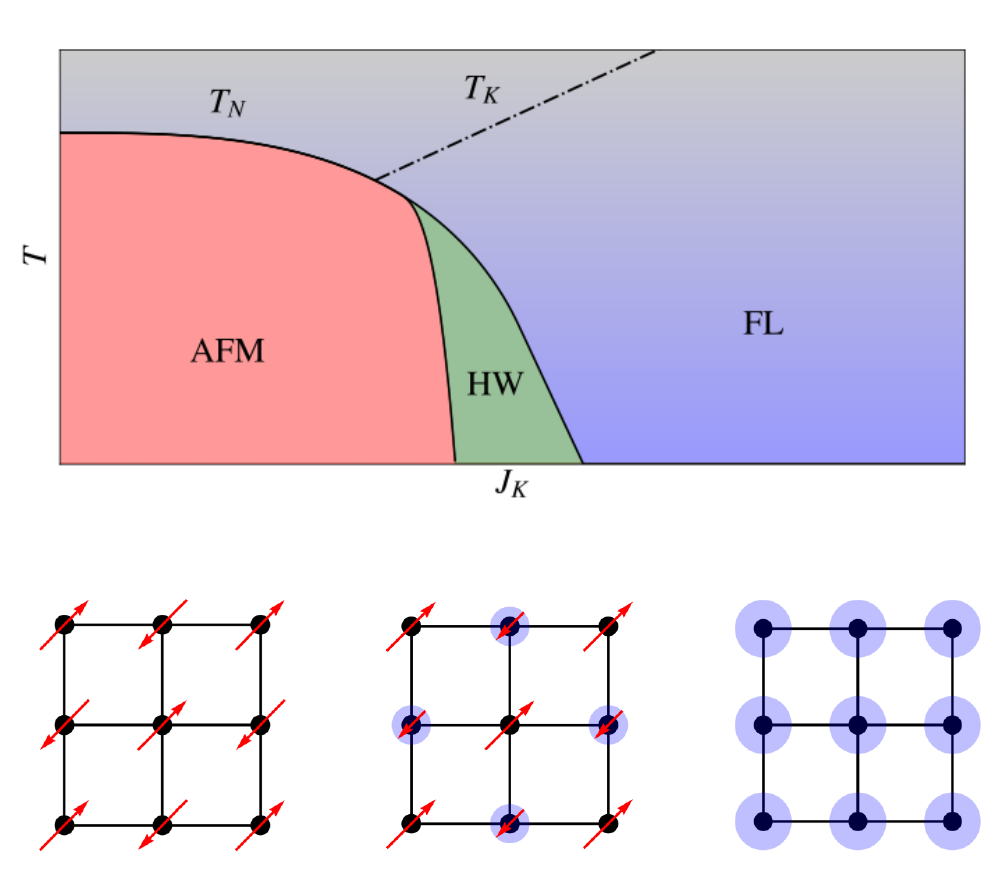}	
   \put(12,30){\small{AFM}}
   \put(48,30){\small{HW}}
   \put(83,30){\small{FL}}
    \put(0,83){(a)}
    \put(0,32){(b)}
   \end{overpic}
\caption{
(a) Schematic phase diagram of the square-lattice Kondo-Heisenberg model near half filling as function of Kondo coupling $J_K$ and temperature $T$, as deduced from our mean-field analysis. A ferrimagnetic hybridization-wave (HW) phase occurs between the antiferromagnet (AFM) and the paramagnetic heavy Fermi liquid (FL). $T_K$ and $T_N$ denote the Kondo and N\'eel temperatures, respectively, while solid (dashed) lines correspond to phase transitions (crossovers).
We note that a finite $T_N$ requires the presence of a (weak) Ising anisotropy or (weak) interlayer coupling or both.
(b) Real-space cartoons of the AFM, HW, and FL phases, where blue circles (red arrows) represent the Kondo hybridization $r_i$ (local magnetization $m_i$), respectively, with the symbol size corresponding to the magnitude of the respective mean-field parameter. 
}
    \label{fig:phases_schematic}
\end{figure}

In this work, we expose a different and unexpected setting for partial Kondo screening, namely an unfrustrated Kondo lattice with collinear antiferromagnetic order. Using a parton mean-field theory (MFT) applied to a square-lattice Kondo-Heisenberg model, we demonstrate that a Kondo hybridization-wave (HW) phase is realized in the regime where antiferromagnetic order and Kondo screening coexist and compete, Fig.~\ref{fig:phases_schematic}. The HW phase exists at and near half filling of the conduction band. We determine the mean-field phase diagram as function of temperature, Kondo coupling, and band filling, and compute the band structures. We show that the HW phase is ferrimagnetic and may display a non-monotonic temperature evolution of the total magnetization.

The remainder of the paper is organized as follows: in Sec.~\ref{sec:model} we introduce the Kondo-Heisenberg model and discuss general aspects of phases and their symmetries. In Sec.~\ref{sec:MFT} we describe the MFT and self-consistency equations which we solve. Numerical results from this MFT are exposed in Sec.~\ref{sec:mfresults}, both at and away from half-filling. In Sec.~\ref{sec:beyond_MFT} we touch upon the physics beyond mean-field theory, and we close the paper with a summary and outlook. Appendix~\ref{app:bands} presents details of the mean-field band structures, and Appendix~\ref{app:delta_neq_1} studies the model with explicit sublattice modulation of the Kondo coupling to uncover the crossover from spontaneous to forced HW formation.

\section{Model and general considerations}
\label{sec:model}

We consider the Kondo-Heisenberg Hamiltonian on a bipartite square lattice, $\mathcal{H}=\mathcal{H}_{\rm c}+\mathcal{H}_K+\mathcal{H}_{\rm Heis}$, with
\begin{eqnarray}
    \mathcal{H}_{\rm c}&=& -t\sum_{\langle i\nu,j\eta \rangle\sigma}(c_{i\nu\sigma}^\dagger c_{j\eta\sigma}+h.c.)\nonumber\\
    &&-t^\prime\sum_{\langle i\nu,j\nu \rangle\sigma}(c_{i\nu\sigma}^\dagger c_{j\nu\sigma}+h.c.), \label{eq:H_1} \\
    \mathcal{H}_{K}&=& \frac{1}{2}\sum_{i\nu\sigma\sigma^\prime} J_K^\nu c_{i\nu\sigma}^\dagger \vec{\tau}_{\sigma\sigma^\prime}c_{i\nu\sigma^\prime} \cdot \vec{S}_{i\nu}, \label{eq:H_2}\\
     \mathcal{H}_{\rm Heis}&=& J\sum_{\langle i\nu,j\eta \rangle} \vec{S}_{i\nu} \cdot \vec{S}_{j\eta}\label{eq:H_3},
\end{eqnarray}
where $i\nu$ denotes a lattice site in unit cell $i$ and sublattice $\nu\in \{A,B\}$. $\mathcal{H}_{\rm c}$ describes electron hopping to first and second neighbors, $\mathcal{H}_{K}$ the local Kondo interaction, and $\mathcal{H}_{\rm Heis}$ the Heisenberg interaction between neighboring magnetic moments. The conduction-band filling is given by $n_c=\sum_{i\nu\sigma}\langle c_{i\nu\sigma}^\dagger c_{i\nu\sigma}\rangle/N_s$, with $N_s$ the number of lattice sites. For $t'=0$ and $n_c=1$ the conduction band features perfect nesting, which will become relevant for some of the results below.


\subsection{Symmetries and phases}

If the Kondo coupling is sublattice-independent, $J_K^A=J_K^B\equiv J_K$, the model features full lattice-translational symmetry, in addition to SU(2) spin symmetry. For large $J_K>0$ the system is expected to realize a Kondo-screened heavy Fermi liquid (Kondo insulator) for conduction-band filling $n_c\neq 1$ ($n_c=1$), respectively, both respecting the model's symmetries.

In contrast, for large $J>0$ the local moments will form a collinear antiferromagnetic state with ordering wavevector $\bf Q=(\pi,\pi)$, spontaneously breaking SU(2) and translation symmetry. This state preserves a combination of a spin rotation by $\pi$ about an axis perpendicular to the polarization axis ($C_2$) and a lattice translation by one site ($\bm t$) which we refer to as $[C_2\vert\vert\bm t]$~\footnote{This transformation is equivalent to the composition of  time-reversal symmetry along with a translation symmetry by one lattice site, which maps the $A$ sublattice into the $B$ sublattice.}, inspired in the notation used to describe altermagnets~\cite{Libor_PhysRevX_2022}; this symmetry ensures spin-degenerate bands.

We note that the strictly two-dimensional model cannot display finite-temperature magnetic order by the Mermin-Wagner theorem \cite{loss2011}; the MFT used below is blind to this. However, either small Ising anisotropy or small interlayer coupling will render the N\'eel temperature finite and sizable. We therefore expect that our finite-$T$ mean-field results for $\mathcal{H}$ apply to systems with small Ising anisotropy or small interlayer coupling.


\subsection{Hybridization waves and ferrimagnetism}
\label{sec:ferrigen}

Hybridization waves refer to states where the effective Kondo screening strength spontaneously breaks lattice translation symmetry. As will be detailed below, this can happen in the regime where Kondo screening and antiferromagnetism coexist and compete: The $[C_2\vert\vert\bm t]$ symmetry of the antiferromagnet can be spontaneously broken by sublattice-modulated Kondo screening. This symmetry breaking induces a spin-dependent band splitting and also disrupts the cancellation of the magnetizations of the two sublattices, because the moments acquire sublattice-dependent amplitudes due to modulated screening. As a result, the antiferromagnetic HW state generically becomes a ferrimagnet. We note that the resulting total magnetization may vanish at $T=0$ at the mean-field level if the state is a band insulator; no such vanishing is expected beyond mean-field. Further, the sublattice inequivalence of the HW state implies a secondary charge density wave with wavevector $\bf Q$ unless the model displays particle--hole symmetry.

Our mean-field results described in Sec.~\ref{sec:mfresults} indicate that the HW state is realized at and close to half filling. The qualitative finite-temperature phase diagram is shown in Fig.~\ref{fig:phases_schematic}; the HW phase is typically bounded by first-order phase transitions.

If the model displays sublattice-dependent Kondo couplings, $J_K^A\neq J_K^B$, sublattice symmetry is broken explicitly, and the HW phase ceases to be a symmetry-distinct phase. We will present a mean-field treatment of this situation in Appendix~\ref{app:delta_neq_1}.

Finally, we note that the HW phase advertised here does not strongly disrupt the antiferromagnetic order, i.e., the modulation wavevector remains $Q=(\pi,\pi)$. This is different from the strong charge and screening modulation found in Ref.~\onlinecite{Yukitoshi_2013_PRL} at quarter filling, where a distinct antiferromagnetic order arises due to the effective removal of local moments.


\section{Mean-Field Theory}
\label{sec:MFT}

The Kondo-Heisenberg model $\mathcal{H}$ cannot be solved exactly, and we employ a parton MFT to obtain approximate solutions \cite{read83,coleman83,read84,Yu_2000,Yu_2010,Zhao_altermagnetism2025, Coqblin_PRB_2003,iglesias_PRB1997,vojta08}. We use Abrikosov fermions to express the spin degrees of freedom, i.e. $ \vec{S}_{i\nu} 
=\frac{1}{2}f_{i\nu\sigma}^\dagger \vec{\tau}_{\sigma\sigma^\prime}f_{i\nu\sigma^\prime}$, together with the constraint $\sum_\sigma f_{i\nu\sigma}^\dagger f_{i\nu\sigma}=1$. The MFT comes with a U(1) gauge redundancy, and corrections to mean-field theory also include gauge fluctuations, see Sec.~\ref{sec:beyond_MFT} below.

Both the Kondo and Heisenberg interactions are decoupled by a spin-singlet hopping term each; in addition we allow for (anti)ferromagnetism by introducing collinear sublattice-dependent magnetizations for the $c$ and $f$ fermions which we take to point along $\hat z$. We restrict our calculation to a mean-field unit cell of two sites which is periodically repeated. After Fourier transformation the effective MFT Hamiltonian reads
\begin{eqnarray}
    \mathcal{H}^{\rm MF}&=&\sum_{\bm q, \sigma }\begin{pmatrix}
         c^\dagger_{\bm{q} A\sigma}  & c^\dagger_{\bm{q} B\sigma}  &  f^\dagger_{\bm{q} A\sigma} & f^\dagger_{\bm{q} B\sigma} 
    \end{pmatrix}
   \mathbb{H}_{4\times 4}^{\sigma}(\bm q)
  \begin{pmatrix}
         c_{\bm{q} A\sigma} \\
        c_{\bm{q} B\sigma} \\
        f_{\bm{q} A\sigma} \\
        f_{\bm{q} B\sigma} 
    \end{pmatrix}\label{eq:MFT_Hamiltonian}\nonumber\\
    && + N_s\left[ J_K^A m_A^f m_A^c +J_K^B m_B^f m_B^c \right] \nonumber\\
    && + N_s\left[ \frac{J_K^A}{2}|r_A|^2+\frac{J_K^B}{2}|r_B|^2 \right] \nonumber\\
    && +N_s\left[ z_1J|\chi_1|^2 + z_1 J m_A^fm_B^f  \right]\nonumber\\
    && -N_s(\lambda_A +\lambda_B) + N\mu
\end{eqnarray}
with momenta $\bm{q}$ from the magnetic Brillouin zone. The parameters $m_\nu^{c,f}$ and $r_\nu$ measure the $c,f$ magnetization and Kondo hybridization, respectively, for sublattice $\nu$, $\chi_1$ describes the spinon hopping, $\mu$ is the $c$-electron chemical potenial and $\lambda_\nu$ the Lagrange multipliers to fix the $f$ occupation. The single-particle part is encoded in the matrix
\begin{eqnarray}
      \mathbb{H}_{4\times 4}^{\sigma}(\bm q)&=&\begin{pmatrix}
        \mathcal{H}_{cc}^{\sigma} & \mathcal{H}_{cf}^{\sigma} \\
        \mathcal{H}_{fc}^{\sigma} & \mathcal{H}_{ff}^{\sigma}
    \end{pmatrix}
\end{eqnarray}
with $2\times2$ blocks for $c$ and $f$ fermions:
\begin{eqnarray}
     \mathcal{H}_{cc}^{\sigma}&=&\begin{pmatrix}
           -t^\prime\varepsilon_{1}(\bm q) -\mu-\frac{ \sigma J_K^A  m_A^f }{2} & -t\varepsilon_{0}(\bm q) \\
            -t\varepsilon_{0}(\bm q) &-t^\prime\varepsilon_{1}(\bm q) -\mu+ \frac{ \sigma J_K^B  m_B^f }{2} 
     \end{pmatrix}\,,\nonumber\\
     \mathcal{H}_{cf}^{\sigma}&=&\begin{pmatrix}
        \frac{ J_K^Ar_A}{2} & 0\\
          0 & \frac{ J_K^Br_B}{2}
     \end{pmatrix},\nonumber\\
          \mathcal{H}_{ff}^{\sigma}
        &=&\begin{pmatrix}
        \lambda_A+ h_A^\sigma & -\frac{J}{2}\chi_1\varepsilon_0(\bm q) \\
        -\frac{J}{2}\chi_1 \varepsilon_0(\bm q) & \lambda_B + h_B^\sigma
     \end{pmatrix}\nonumber,
\end{eqnarray}
where we have introduced local molecular fields, $h_\nu^\sigma$, and the dimensionless dispersion functions $\varepsilon_{0,1}(\bm q)$:
\begin{eqnarray}
    h_A^\sigma&=&\frac{\sigma}{2}\left(J_K^A  m_A^c+z_1 J m_B^f  \right), \\
    h_B^\sigma&=&-\frac{\sigma}{2}\left(J_K^B  m_B^c+z_1 J m_A^f\right),\\
    \varepsilon_0(\bm q)&=&2\left[\cos q_x +\cos q_y\right],\\
    \varepsilon_{1}(\bm q)&=&2\left[\cos(q_x+q_y)+\cos(q_x-q_y)\right].
\end{eqnarray}
The self-consistency equations are given by 
\begin{eqnarray}
    m_\nu^c&=&\frac{(-1)^{\delta_{B,\nu}}}{2N_s}\sum_{\bm q \sigma} \sigma \langle c^\dagger_{\bm q \nu\sigma} c_{\bm q \nu\sigma} \rangle,\\
    m_\nu^f&=&\frac{(-1)^{\delta_{A,\nu}}}{2N_s}\sum_{\bm q \sigma} \sigma \langle f^\dagger_{\bm q \nu\sigma} f_{\bm q \nu\sigma} \rangle,\\
     r_\nu&=&-\frac{1}{N_s}\sum_{\bm q\sigma } \langle c_{\bm q \nu\sigma}^\dagger f_{\bm q \nu\sigma}+ f_{\bm q \nu\sigma}^\dagger c_{\bm q \nu\sigma}\rangle ,\\  
    \chi_1&=& \frac{1}{2z_1 N_s} \sum_{\bm q\sigma } \langle f^\dagger_{\bm q A \sigma }f_{\bm q B \sigma } + f^\dagger_{\bm q B \sigma }f_{\bm q A \sigma }\rangle\varepsilon_0(\bm q),
\end{eqnarray}
where the expectation values are computed from the MFT Hamiltonian \eqref{eq:MFT_Hamiltonian} at a temperature $T$. The factor $(-1)^{\delta_{\mu,\nu}}$ takes into account the magnetization orientation of the $c$ and $f$ fermions~\footnote{Note that we have restricted the solutions for the hybridization $r_\nu$ and hopping parameter $\chi_1$ to be real.}. In what follows, we also make use of the staggered magnetization $m_s^{c,f}=m_A^{c,f}+m_B^{c,f}$, uniform magnetization $m_u^{c,f}=m_A^{c,f}-m_B^{c,f}$ of the $c$ and $f$ electrons, the total uniform magnetization $m_{\rm tot}=|m_u^c-m_u^f|$ \footnote{We recall that the definition of the mean-field parameters $m_\nu^{c,f}$ include a staggered sign.}, average hybridization $r_{\rm av}=\frac{1}{2}(r_A+r_B)$ and hybridization difference $\Delta r=\vert r_B-r_A\vert$~\footnote{The sign convention in the uniform and  staggered magnetization comes from the $(-1)^{\delta_{\mu,\nu}}$ factor which introduces a staggered orientation of the sublattices.}. The chemical potentials are determined from
\begin{eqnarray}
    \lambda_\nu &\rightarrow& \frac{1}{N_s}\sum_{\bm q\sigma} \langle f^\dagger_{\bm q\nu\sigma}f_{\bm q\nu\sigma} \rangle =1,\\
     \mu &\rightarrow& \frac{1}{N}\sum_{\bm q\nu\sigma} \langle c^\dagger_{\bm q\nu\sigma}c_{\bm q \nu\sigma} \rangle =n_c.
\end{eqnarray}

Using random initializations (typically 100) for the mean-field parameters, we solve the mean-field equations via a conventional iterative approach in tandem with a python build-in root finding function. We then select the solution with the lowest free energy
\begin{eqnarray}
    \mathcal{F}=\mathcal{E}_0 - \frac{1}{\beta}\sum_{\bm q,n,\sigma}\ln \left(1+e^{-\beta \varepsilon_n^\sigma(\bm q)}\right),
\end{eqnarray}
where $\mathcal{E}_0$ is the constant energy term in Eq.~\eqref{eq:MFT_Hamiltonian} and $\varepsilon_n^\sigma(\bm q)$ are the eigenvalues of the $q$-dependent matrix $\mathbb{H}$. For $t'=0$ and $n_c=1$ the system obeys particle--hole symmetry such that $\mu=\lambda_\nu=0$.


\section{Results from mean-field theory}
\label{sec:mfresults}

\subsection{Mean-field phases}

The MFT realizes the following phases:
\begin{itemize}
\item a Kondo-screened paramagnet, with both $r$ and $\chi_1$ non-zero, but $m^c=m^f=0$; this is a heavy Fermi liquid (FL), but at half-filling can also be a Kondo insulator (KI);
\item a local-moment antiferromagnet (AFM), with $m_A^f=m_B^f\neq 0$ and $\chi_1=r=0$; the Kondo coupling also induces $m_A^c=m_B^c\neq 0$;
\item a heavy-fermion antiferromagnet (HF-AFM) which also has non-zero $r$ and $\chi_1$ in addition to non-zero sublattice magnetizations;
\item a HW phase where $r_A\neq r_B$ in the presence of magnetic order; this implies $m_A^f\neq m_B^f$ and $m_A^c\neq m_B^c$;
\item a decoupled phase with $m^c=m^f=0$ as well as $\chi_1=r=0$.
\end{itemize}

Most of the numerical results shown below have been obtained for fixed $t=1$, $J/t=0.1$, and varying $J_K$ as well as $t'$ and $n_c$. Momentum-space summations have been performed using a grid of $50^2$ ($100^2$) $\bm{q}$ points at high (low) temperatures, respectively. The minimum temperature used was $10^{-3}$.


\begin{figure}[tb]
    \centering\begin{overpic}[width=\columnwidth]{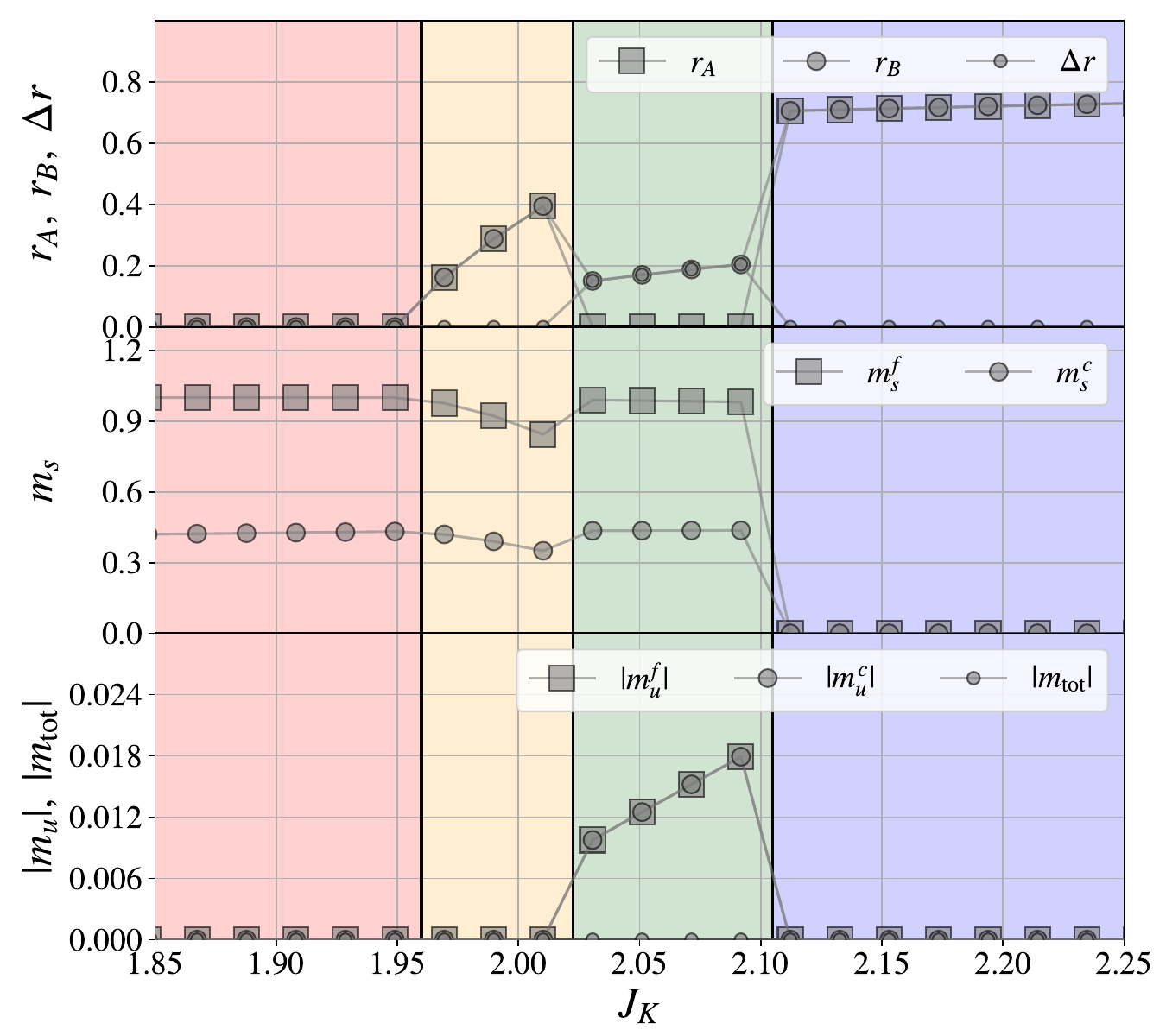}
    \put(20,88){\small{AFM}}
    \put(36,88){\small HF-AFM}
    \put(55,88){HW}
    \put(79,88){KI}
    \put(14,84){(a)}
    \put(14,57.5){(b)}
    \put(14,31){(c)}
    \end{overpic}
    \caption{
    Mean-field parameters for the square-lattice Kondo-Heisenberg model at half filling, $n_c=1$, obtained in the $T\to 0 $ limit as a function of the Kondo coupling $J_K$. (a) Kondo hybridization parameter $r$. (b) Staggered magnetization $m_s$. (c) Uniform magnetization $m_u$.
    }
    \label{fig:MFT_delta=1}
\end{figure}

\subsection{Half-filling, $t'=0$}
\label{sec:halffill}

We start by presenting results for the Heisenberg-Kondo model at half-filling, $n_c=1$, with nearest-neighbor hopping only, $t'=0$. The evolution of the mean-field parameters at $T=0$ is illustrated in Fig.~\ref{fig:MFT_delta=1}. Previous mean-field studies \cite{Li_MFT_square_2015,Fabrizio_VMC_MFT_2013,Yu_2000,Yu_2010} of this model had identified three distinct phases as function of increasing $J_K$, namely AFM, HF-AFM, and KI.
Remarkably, our analysis identifies the HW phase as an additional phase stabilized in a relatively narrow window between the HF-AFM and KI phases. Here, the hybridization parameter $r$ vanishes for one sublattice (spontaneously chosen) while being finite for the other. The phase is therefore uniquely characterized by $\Delta r$ being non-zero; as explained above, this also implies non-zero $m_u^c$ and $m_u^f$. Notably, the HW phase is bounded by first-order transitions.
A similar partial hybridization was previously observed in other models \textit{away} from half filling \cite{lacroix96,motome10,peters17,Huang_PRB_2019_chain,Yukitoshi_2013_PRL}. We note that this phase only appears as MFT solution if the variational space allows for sublattice-dependent hybridization, which explains why this phase was absent in previous studies on the same model. 

\begin{figure}[tb]
    \centering
    \begin{overpic}[width=\columnwidth]{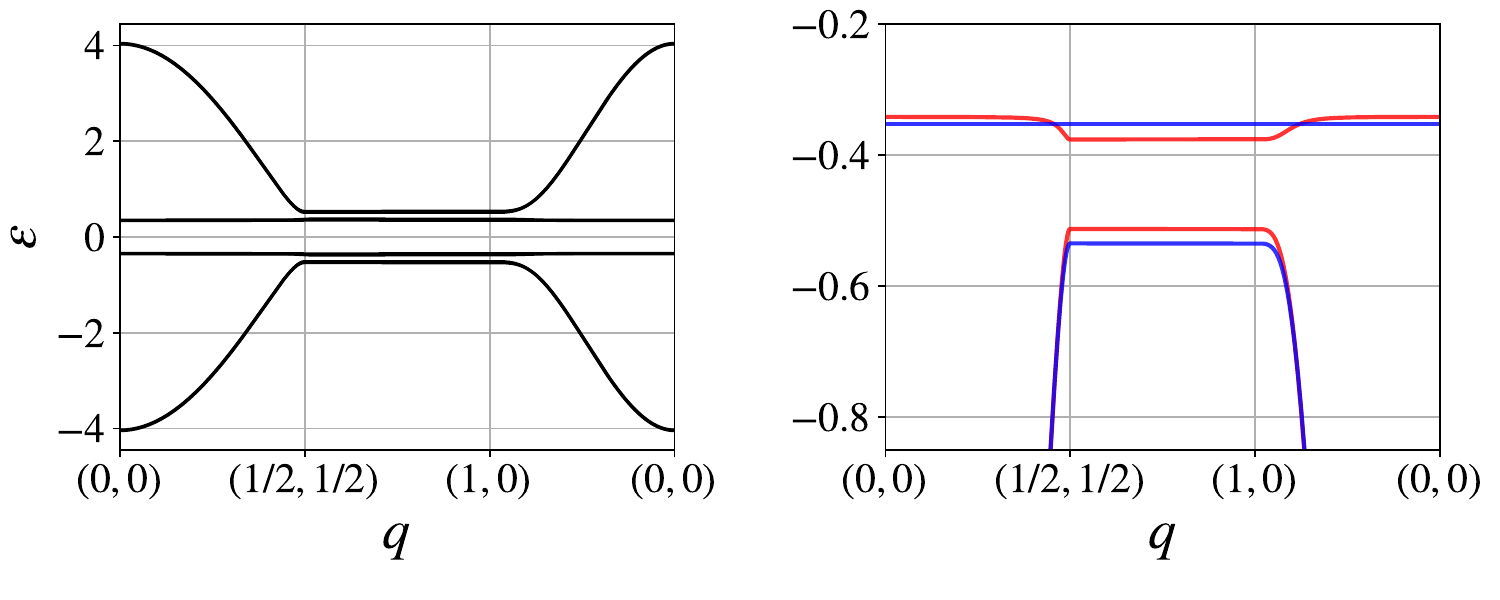}	
    \end{overpic}
    \caption{Bands of the MFT Hamiltonian, i.e., eigenvalues of $\mathbb{H}$ along a path in the Brillouin zone, for the HW phase at $n_c=1$, $t'=0$, and $J_K=2.05$. The right panel illustrates the same bands for a smaller energy range: blue (red) lines correspond to bands of the unhybridized (hybridized) sublattice, respectively.
    }
    \label{fig:MFT_delta=1_bands_PKS}
\end{figure}

All of the phases are insulating. The MFT bands of the HW phase are illustrated in Fig.~\ref{fig:MFT_delta=1_bands_PKS}. The partial hybridization of the system results in a set of unhybridized bands, with a flat band in the $f$ sector, corresponding to one of the spin directions; the bands for the other spin direction are hybridized. For further discussion regarding the energy bands of the four distinct phases shown in Fig.~\ref{fig:MFT_delta=1} we refer the reader to Appendix~\ref{app:bands}.

\begin{figure}[tb]
    \centering\begin{overpic}[width=\columnwidth]{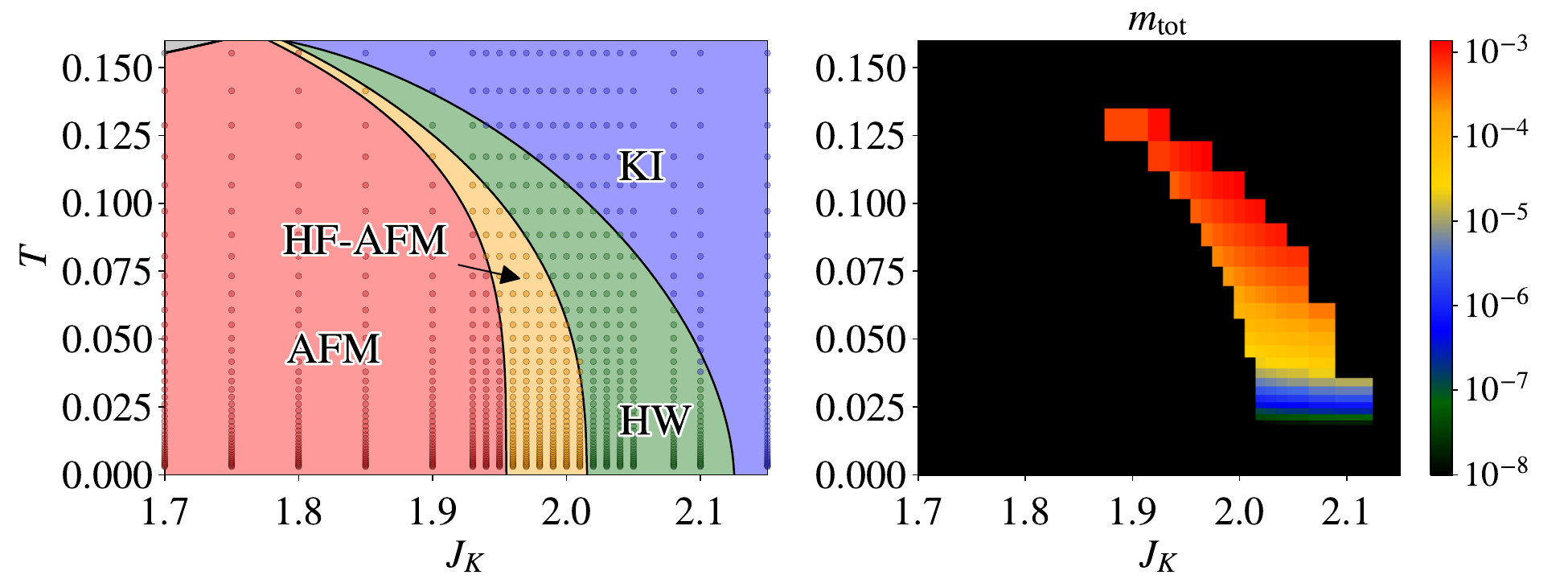}	
    \put(6,36){(a)}
    \put(55,36){(b)}
    \end{overpic}
    \caption{(a) Mean-field phase diagram of the square-lattice Kondo-Heisenberg model as function of temperature $T$ and Kondo coupling $J_K$ at $n_c=1$ and $t'=0$. Dots show the locations where MFT results were obtained; phase boundary lines are guides to the eye.
    (b) Corresponding total magnetization, being finite only in the HW phase.
   }
    \label{fig:Tot_Mag_delta1}
\end{figure}

\begin{figure}[bt]
  \centering\begin{overpic}[width=\columnwidth]{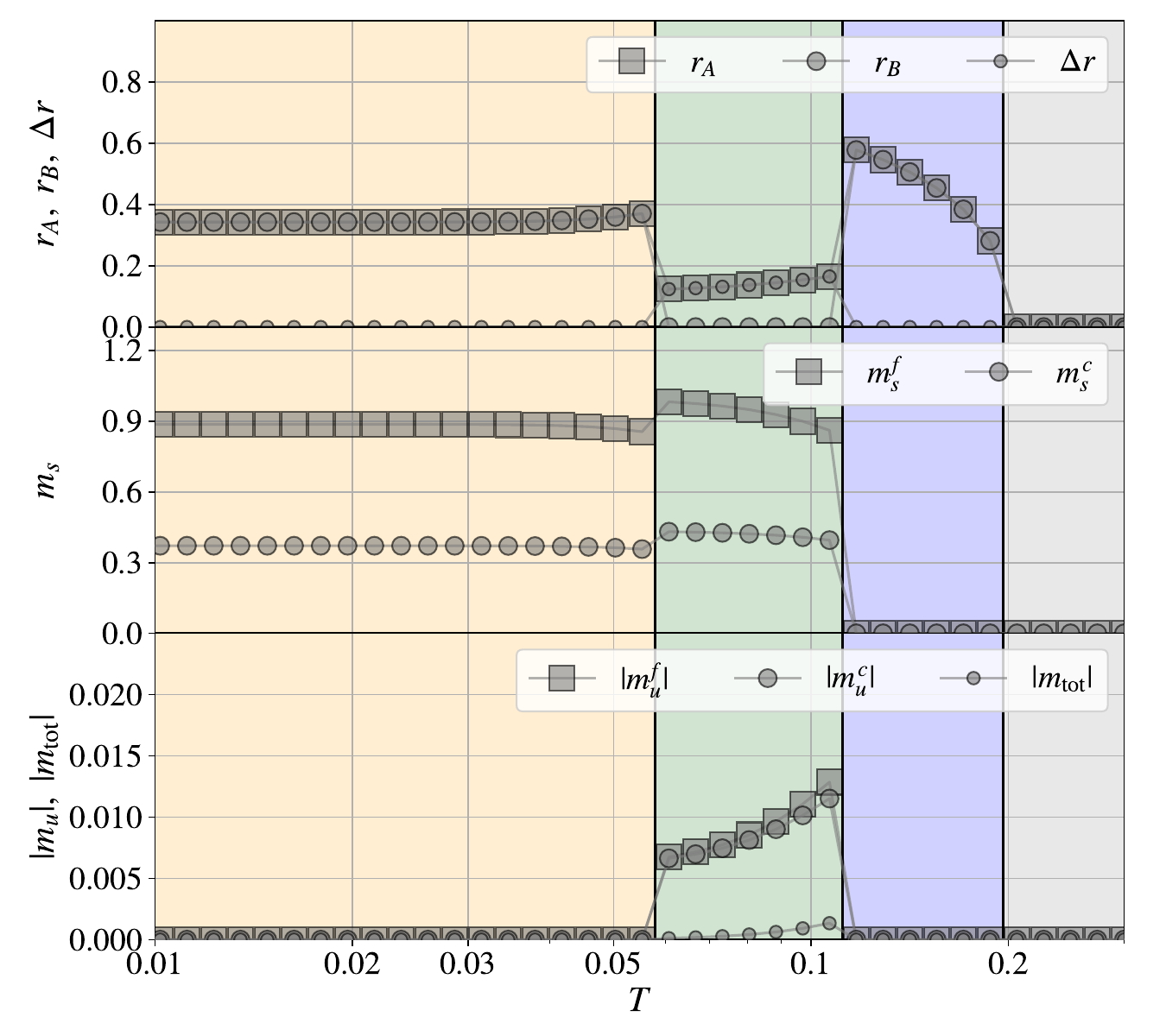}
    \put(27,88){\small{HF-AFM}}
    \put(61,88){HW}
    \put(77,88){KI}
    \put(86,88){Decoup}
    \put(14,84){(a)}
    \put(14,57.5){(b)}
    \put(14,31){(c)}
    \end{overpic}
    \caption{Mean-field parameters as in Fig.~\ref{fig:MFT_delta=1}, but now as function of temperature $T$ at fixed  $J_K=2.0$. 
    }
    \label{fig:T_transitions}
\end{figure}

The finite-temperature mean-field phase diagram is shown in Fig.~\ref{fig:Tot_Mag_delta1}(a). All zero-temperature phases continue to exist at finite $T$, with the boundaries to the symmetry-broken phases shifting to smaller $J_K$ due to thermal fluctuations; at high $T$ the decoupled phase is realized. The HW phase continues to be sandwiched between HF-AFM and KI; it extends down to $J_K\approx 1.8$. At small $J_K$ the thermal transition is between the decoupled and AFM phases, with the N\'eel temperature being determined by a combination of $J$ and $J_K$. The temperature evolution of the mean-field parameters is illustrated in Fig.~\ref{fig:T_transitions} for $J_K=2.0$ where the HW phase exists at intermediate $T$.

Results for the total magnetization are in Fig.~\ref{fig:Tot_Mag_delta1}(b). This is non-zero only in the HW phase, as follows from the symmetries discussed in Sec.~\ref{sec:ferrigen}. Interestingly, it vanishes at $T=0$ because the mean-field state is a gapped band insulator. Since its bands are spin-split, finite temperature leads to unequal spin populations resulting in a finite (but exponentially small) total magnetization; $m_{\rm tot}$ is thus a non-monotonic function of $T$.

MFT results for the model with explicit sublattice-symmetry breaking, $J_K^A\neq J_K^B$, are presented in Appendix~\ref{app:delta_neq_1}.


\begin{figure}[bt]
    \centering\begin{overpic}[width=\columnwidth]{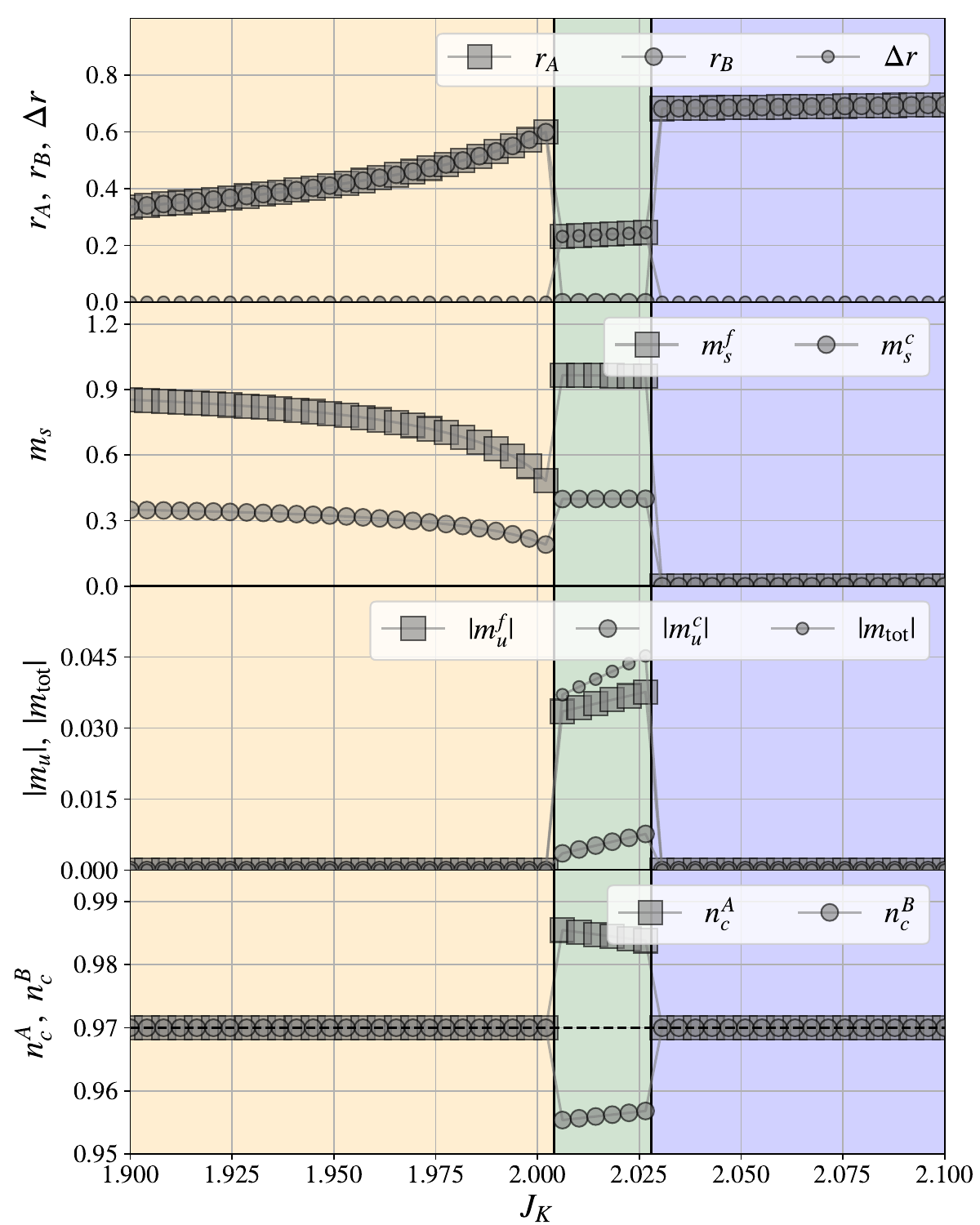}
    \put(23,99){\small HF-AFM}
    \put(47,99){HW}
    \put(63,99){HFL}
    \put(12,95){(a)}
    \put(12,72){(b)}
    \put(12,49){(c)}
    \put(12,26){(d)}
    \end{overpic}
    \caption{Mean-field parameters as in Fig.~\ref{fig:MFT_delta=1}, but now for filling $n_c=0.97$ in the $T\to 0 $ limit. Panel (d) shows the conduction-band filling $n_c^{A,B}$, exposing the secondary charge-density wave in the HW phase.}
    \label{fig:MFT_delta=0.97}
\end{figure}

\subsection{Away from half-filling, $t'=0$}

As discussed in Sec.~\ref{sec:halffill}, the AFM, HF-AFM, HW, and KI phases are all insulating at half-filling, as a band gap is produced either by magnetic order or Kondo screening or both. In particular, for the HW phase this insulating behavior results in a vanishing total magnetization in the $T=0$ limit.
We now consider the case away from half-filling, i.e. $n_c\neq 1$, which yields metallic phases. We are primarily interested in the stability of the HW phase. We focus on fillings $n_c<1$; results for $n_c>1$ identical by the virtue of a particle--hole transformation.

\begin{figure}[bt]
    \centering\begin{overpic}[width=\columnwidth]{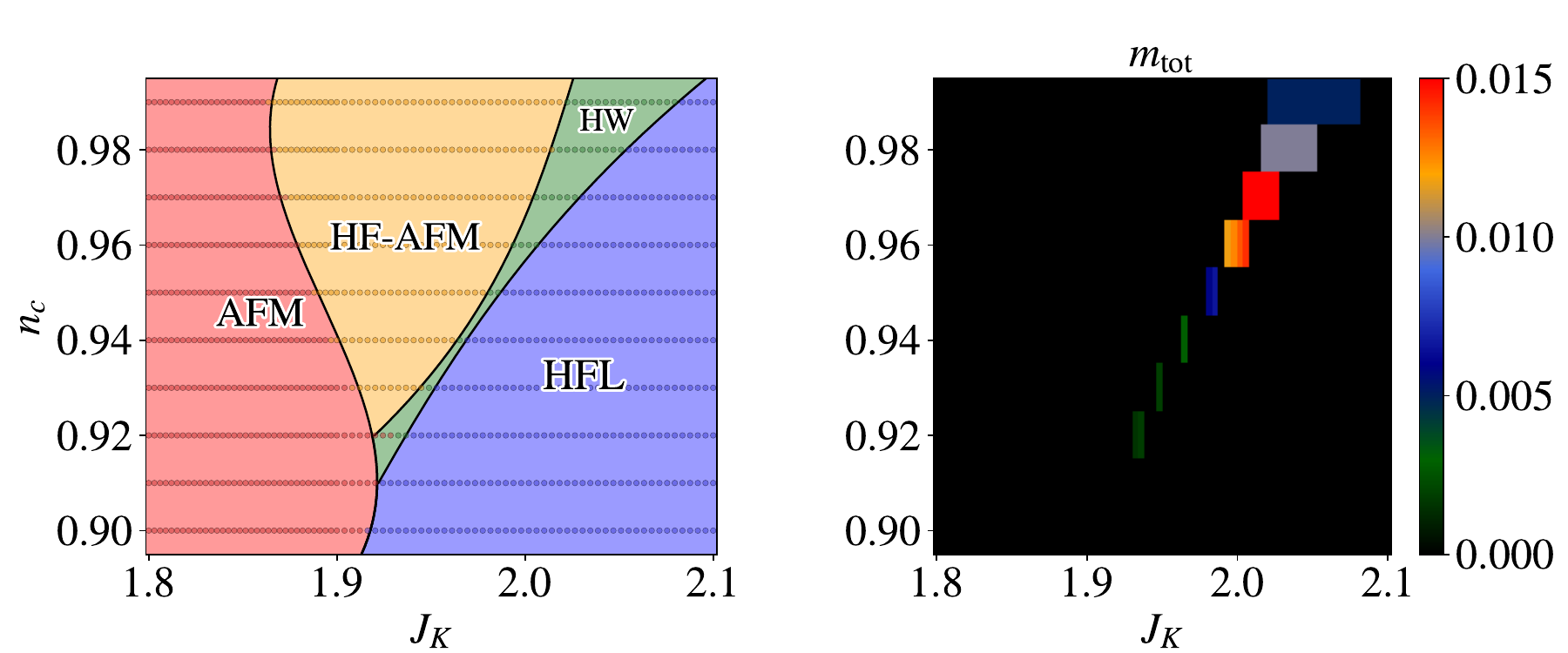}
    \put(4,41){(a)}
    \put(54,41){(b)}
    \end{overpic}
    \caption{
    (a) Mean-field phase diagram and (b) total magnetiztaion as in Fig.~\ref{fig:Tot_Mag_delta1}, but now as function of conduction-band filling $n_c$ and Kondo coupling $J_K$, obtained at $t'=0$ and $T\to 0$.
    }
    \label{fig:MFT_nc_away}
\end{figure}

The evolution of mean-field parameters as function of $J_K$ at fixed filling $n_c=0.97$ is shown in Fig.~\ref{fig:MFT_delta=0.97}, while Fig.~\ref{fig:MFT_nc_away} displays the $T=0$ phase diagram. We see that for $n_c\lesssim 1$ the mean-field parameters display behavior similar to that at half-filling, and thus the AFM, HF-AFM, HW, and Kondo-screened paramagnetic phases survive. As expected, all phases are metallic, thus the large-$J_K$ phase is a heavy Fermi liquid (HFL).

In the HW phase, the total magnetization is now finite and sizeable, also at $T=0$, resulting from the spin-split and partially filled bands. The HW phase exists down to $n_c\approx 0.9$; for smaller fillings we find a direct first-order transition from AFM to HFL. As anticipated, the HW phase is also accompanied by a charge-density modulation, Fig.~\ref{fig:MFT_delta=0.97}(d): The conduction-electron density on A and B sublattices is different, reflecting the broken $[C_2\vert\vert t]$ symmetry.

\begin{figure}[tb]
    \centering
      \centering\begin{overpic}[width=\columnwidth]{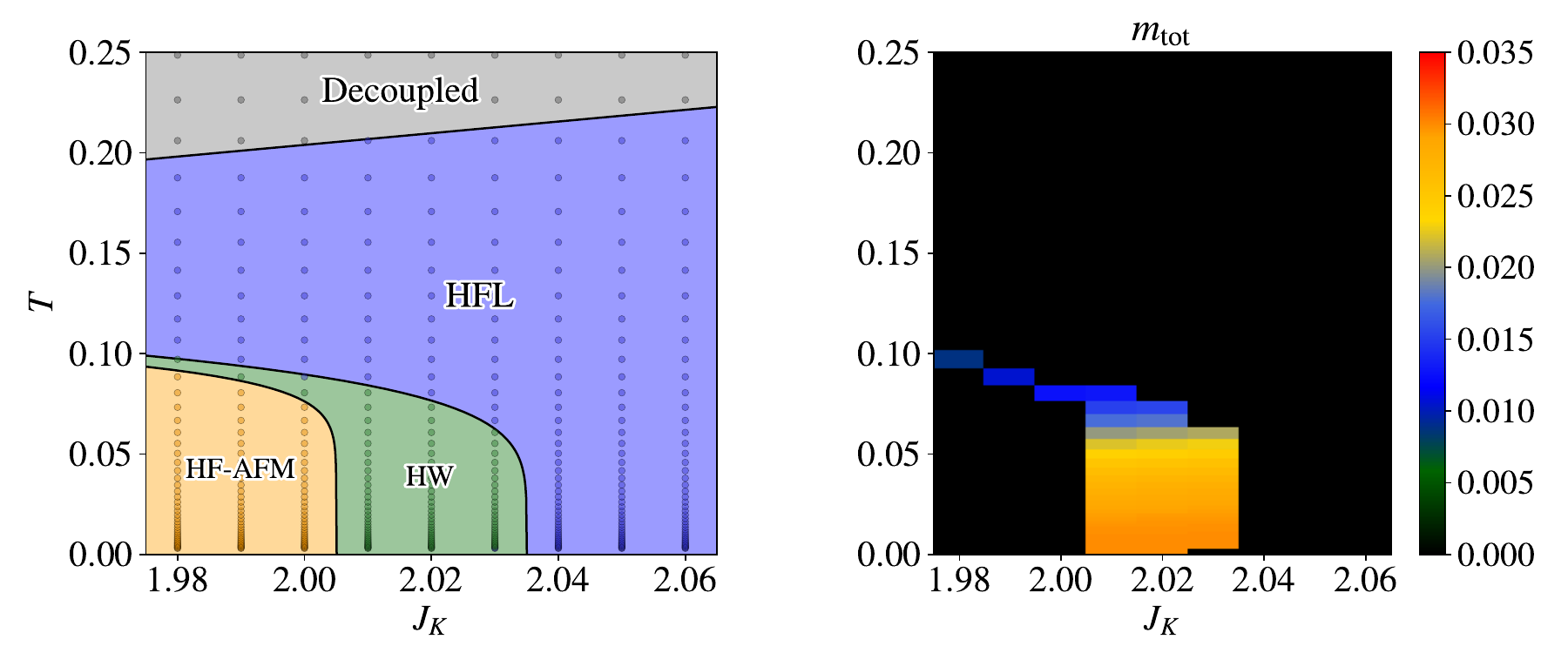}	
    \put(4,42){(a)}
    \put(53,42){(b)}
    \end{overpic}
\caption{ (a) Mean-field phase diagram and (b) total magnetization as in Fig.~\ref{fig:Tot_Mag_delta1}, here as function of temperature $T$ and Kondo coupling $J_K$ at fixed $n_c=0.97$ and $t'=0$.
}
    \label{fig:phase_diagram_temp_nc}
\end{figure}

A portion of the finite-temperature phase diagram at fixed $n_c=0.97$ is shown in Fig.~\ref{fig:phase_diagram_temp_nc}(a). Similar to the half-filled case, Fig.~\ref{fig:Tot_Mag_delta1}(a), the symmetry-breaking phases tend to be suppressed and move to smaller $J_K$ with increasing $T$. The boundary between the decoupled and HFL mean-field phases is determined by $T_K$ and thus monotonically increases with $J_K$.
The total magnetization in the HW phase, Fig.~\ref{fig:phase_diagram_temp_nc}(b), is finite and now monotonically decreases with increasing temperature.


\begin{figure}[tb]
    \centering\begin{overpic}[width=\columnwidth]{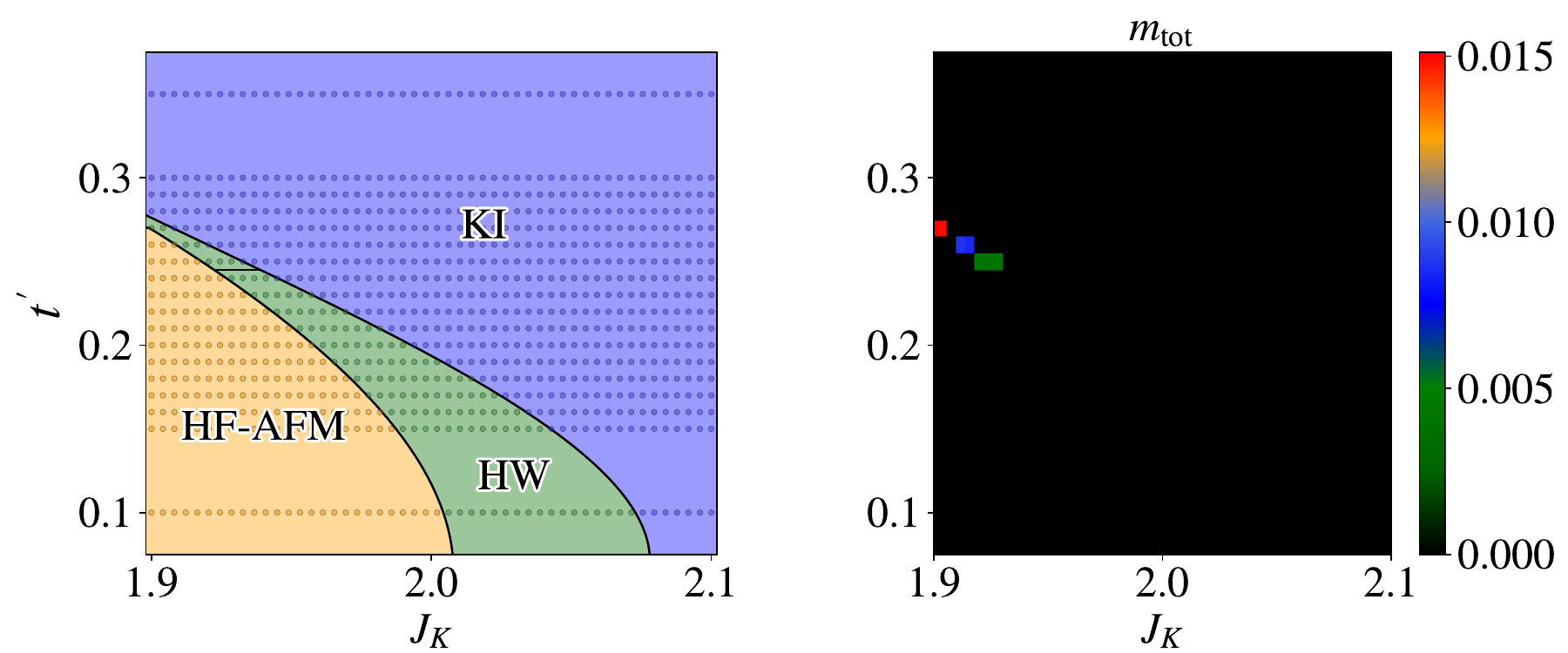}
    \put(2,40){(a)}
    \put(53,40){(b)}
    \end{overpic}
    \caption{ (a) Mean-field phase diagram and (b) total magnetiztaion as in Fig.~\ref{fig:Tot_Mag_delta1}, but here as function of $t'$ and Kondo coupling $J_K$, obtained at $n_c=1$ and $T\to 0$. The HW phase is insulating (metallic) at small (large) $t'$, with the transition shown as solid line.
    }
    \label{fig:MFT_tp_away}
\end{figure}

\subsection{Half-filling, non-zero $t'$}

As the square-lattice tight-binding dispersion displays particle--hole symmetry and perfect nesting at half-filling, we also consider the half-filled but non-nested case by adding a finite second-neighbor hopping $t'$. As before, the main focus is on the fate of the HW phase.

\begin{figure}[bt!]
    \centering\begin{overpic}[width=\columnwidth]{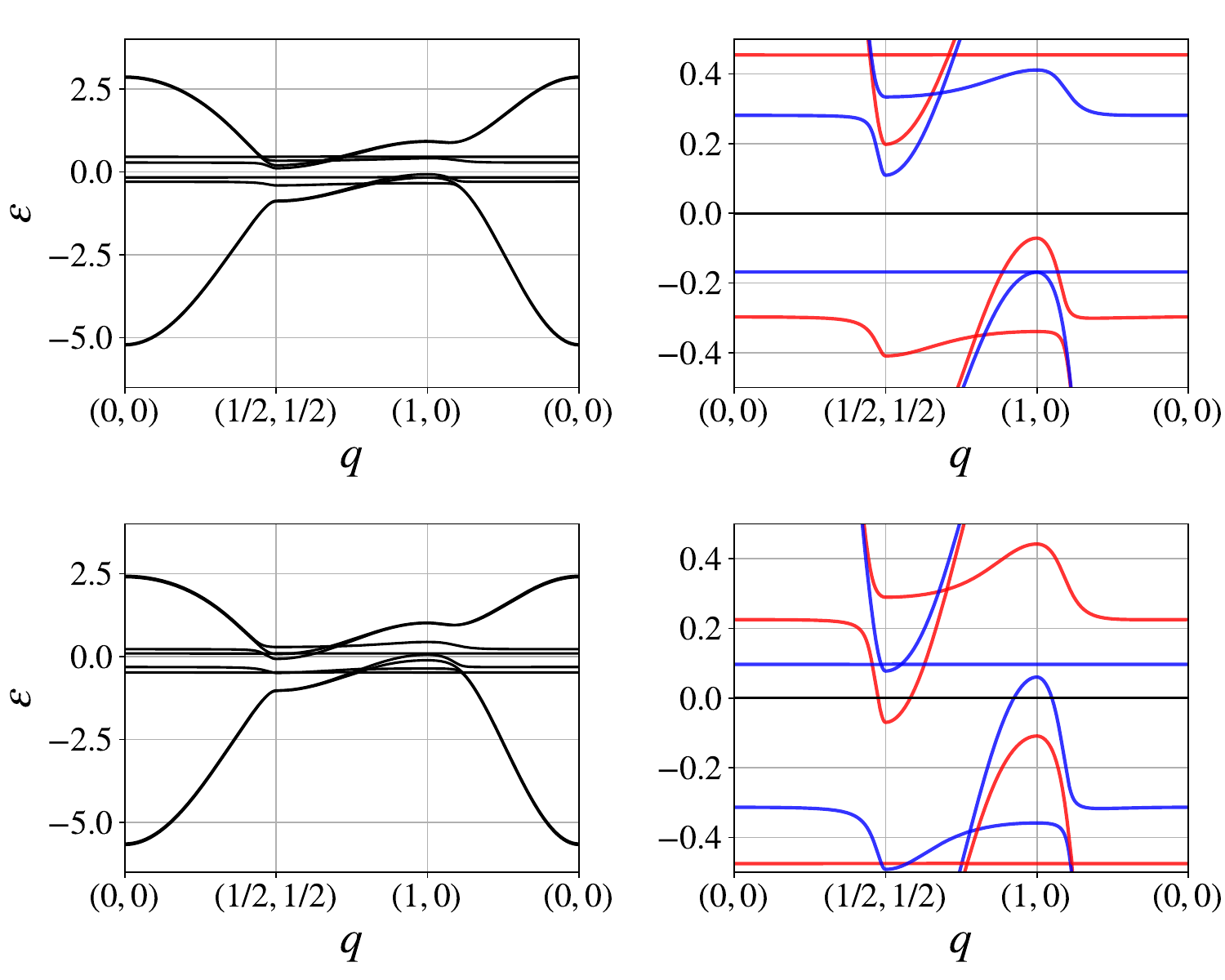}	
    \put(1,35){(b)}
    \put(1,75){(a)}
    \end{overpic}
    \caption{Bands of the MFT Hamiltonian as in Fig.~\ref{fig:MFT_delta=1_bands_PKS}, here for the HW phase at finite $t'$.
    (a) Insulating HW phase where $J_K=1.96$ and $t^\prime=0.2$.
    (b) Metallic HW phase where $J_K=1.90$ and $t^\prime=0.27$.
    }
    \label{fig:MFT_delta=1_bands_PKS_2NN}
\end{figure}

The relevant portion of the zero-temperature phase diagram is shown in Fig.~\ref{fig:MFT_tp_away}(a), now as function of $J_K$ and $t'$. The phase sequence remains unchanged, i.e., the system transits from AFM to a Kondo-screened paramagnet via the HF-AFM and HW phases. The HW phase gets narrower with increasing $t'$ and disappears for $t'\gtrsim 0.3$.
The absence of perfect nesting implies that metallic phases are now possible even at half-filling, with hole and electron pockets of equal total size. Such metallic phases occur for large $t'$ and small band hybridization, the latter coming again from antiferromagnetism or Kondo screening or both. In the portion shown in Fig.~\ref{fig:MFT_tp_away}(a), this happens in the HW phase for $t'>0.25$; the corresponding band structures are displayed in Fig.~\ref{fig:MFT_delta=1_bands_PKS_2NN}. The AFM, HF-AFM, and KI phases becomes metallic only at significantly larger $t'$.
As discussed above, the insulating character of HW phase, here for $t'<0.25$, implies vanishing total magnetization at the mean-field level, whereas $m_{\rm tot}$ is finite for $t'>0.25$, Fig.~\ref{fig:MFT_tp_away}(b).

\begin{figure}[tb!]
    \centering
      \centering\begin{overpic}[width=\columnwidth]{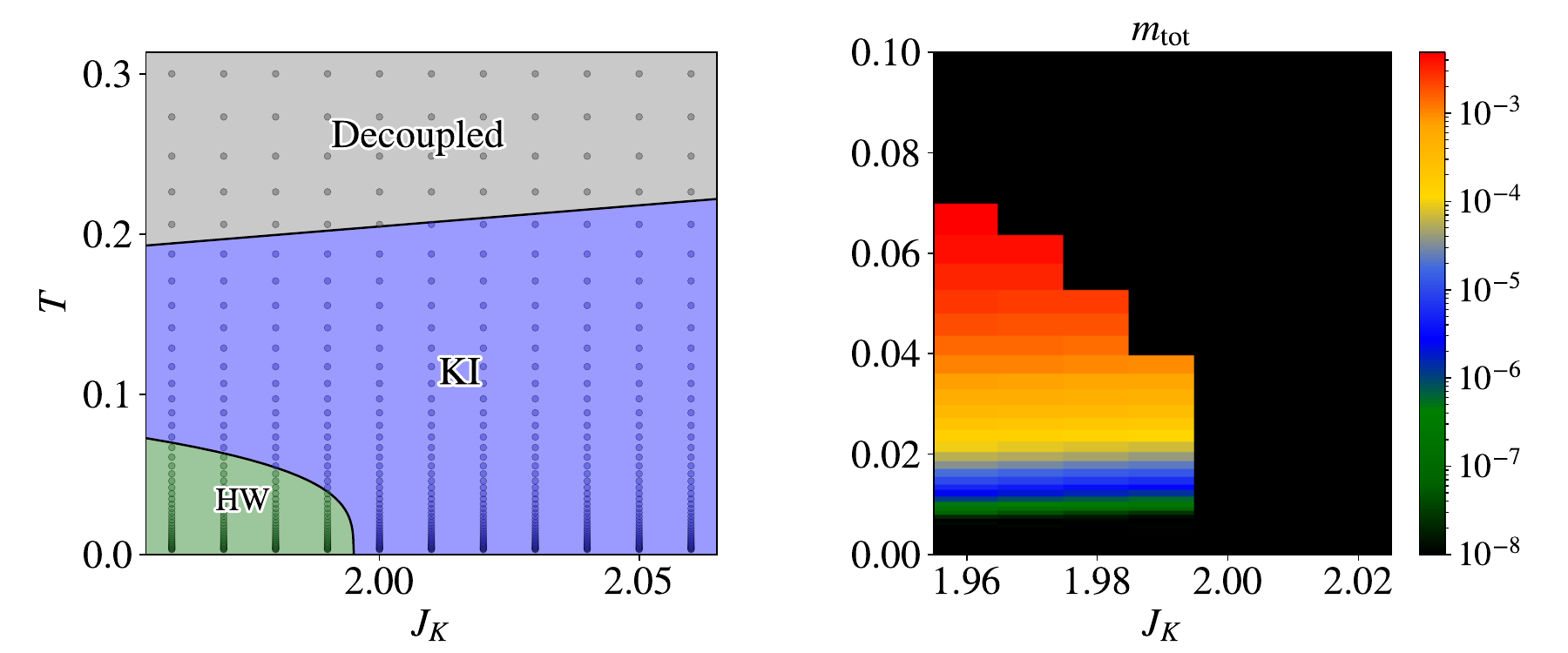}
    \put(2,42){(a)}
    \put(54,42){(b)}
    \end{overpic}
\caption{(a) Mean-field phase diagram and (b) total magnetiztaion as in Fig.~\ref{fig:Tot_Mag_delta1}, here as function of temperature $T$ and Kondo coupling $J_K$ at fixed $t'=0.2$ and $n_c=1$. Note the different temperature axes in (a) and (b).}
    \label{fig:phase_diagram_temp_2NN}
\end{figure}

The corresponding finite-temperature phase diagram at fixed $t'=0.2$ is in Fig.~\ref{fig:phase_diagram_temp_2NN}(a). Here, the HW phase is insulating, and similar to the half-filled case the total magnetization in the HW phase is exponentially suppressed at low $T$, see Fig.~\ref{fig:phase_diagram_temp_2NN}(b).


\section{Beyond mean-field theory}
\label{sec:beyond_MFT}

In this section, we briefly discuss aspects beyond mean-field theory. While corrections to MFT can naturally lead to quantitative changes, e.g., in the location of phase boundaries \cite{Fabrizio_VMC_MFT_2013,Assaad_QMC}, it is worth discussing a few qualitative aspects. Most important is the question which mean-field phases survive as distinct phases and, connected to that, which phase transitions survive. As a general rule, both symmetry-breaking and topology-changing phase transitions must survive. 

We start by noting that, in any Kondo-lattice model, interactions between the local moments are generated via indirect (i.e. Ruderman-Kittel-Kasuya-Yosida, RKKY) exchange. However, the present mean-field theory falls short of capturing RKKY interactions, which is why we have included an explicit Heisenberg interaction. Notably, finite-$T$ magnetic order in the SU(2)-symmetric two-dimensional model is destroyed by thermal fluctuations, even in the presence of long-range RKKY interactions, by the virtue of a generalization of the Mermin-Wagner theorem \cite{loss2011}. The beyond-mean-field discussion in this paper therefore assumes the presence of either a small Ising anisotropy or a small interlayer coupling, both stabilizing finite-$T$ magnetism.

For the situation at hand, the AFM and HF-AFM phases do not differ in their physical symmetries; they also do not differ in their Fermi volume (due to the unit-cell doubling in the antiferromagnet). This implies that they could merge into one phase, but there can still be band-structure-changing Lifshitz transitions as function of $J_K$, as well as a crossover from weak to strong Kondo screening~\cite{vojta08}. The KI and HFL phases do not break any physical symmetries and are therefore expected to be adiabatically connected with the high-temperature decoupled phase. This is consistent with the fact that the temperature-driven transition of Kondo mean-field theories -- where screening disappears upon heating -- is in reality a crossover; this qualitative change is driven by gauge fluctuations. Lastly and most importantly, the HW phase breaks, in addition to the symmetries broken in the AFM and HF-AFM phases, also the $[C_2\vert\vert\bm t]$ symmetry discussed above. Hence, HW must be separated from any other phase by a sharp transition. Since the phase is ferrimagnetic, a continuous transition into this phase will be accompanied by a divergence in the uniform spin susceptibility.


\section{Discussion and Conclusion}
\label{sec:discussion}

In this work, we have revisited the Kondo-Heisenberg model on a square lattice where the Heisenberg interaction alone leads to a N\'eel order of the underlying magnetic moments. At half-filling, previous works had shown that tuning the Kondo coupling $J_K$ in this model leads to three distinct mean-field phases: an antiferromagnetic phase (AFM), a heavy-fermion antiferromagnetic phase (HF-AFM), and a Kondo insulating phase (KI). At a mean-field level, these works constrained the magnitude of the mean-field parameters to be equal in both sublattices. By lifting this constraint, we demonstrate that a fourth phase can be stabilized, namely a hybridization-wave phase, where only one sublattice of the system hybridizes, resulting in a symmetry-breaking phase. We find that this phase is \textit{ferrimagnetic} presenting a weak non-vanishing magnetization. Although this phase had previously been observed for other systems \textit{away} from half-filling in other lattices, our analysis demonstrates that it is stabilized at half-filling in the regular square lattice.

Obvious extensions of our work include the study of the Kondo-antiferromagnet competition with larger mean-field unit cells and on other bipartite lattices, also in $d=3$ space dimensions. Beyond mean-field, the HW phase advertised here should be searched for in quantum Monte-Carlo simulations of Kondo or Kondo-Heisenberg lattice models \cite{Assaad_QMC}; we recall that this phase is narrow and may be difficult to detect.

\emph{Note added}: In the process of finalizing this manuscript for submission, we became aware of a very recent study~\cite{zhong2026theorykondohybridizationwave}
reporting complementary results to our work. The authors study the Kondo lattice at and away from half filling, finding various Kondo hybridization waves. However, their work ignores the possible tendency to magnetic order.

\begin{acknowledgments}
The authors thank P. M. C\^onsoli, O. Erten, C. Kourris, and S. Khatua for discussions and collaborations on related work. We acknowledge financial support from the Deutsche Forschungsgemeinschaft (DFG) through the W\"urzburg-Dresden Cluster of Excellence on Complexity, Topology and Dynamics in Quantum Matter -- \textit{ctd.qmat} (EXC 2147, project-id 390858490) and through SFB 1143 (project-id 247310070). D.L.-G. also acknowledges support from the DFG
through TRR 288 (project-id 422213477, projects A05 and B05) and through QUAST-FOR5249 (project-id 449872909, project P4). In this work, all derivations were performed without the assistance of A.I., nevertheless, we used Claude Opus 5.5 to optimize some of the scripts used for some of the more demanding calculations and to assist with plotting some of the figures presented in this work.

\end{acknowledgments}


\appendix 

\section{Band evolution}
\label{app:bands}

\begin{figure}[tb]
    \centering\begin{overpic}[width=\columnwidth]{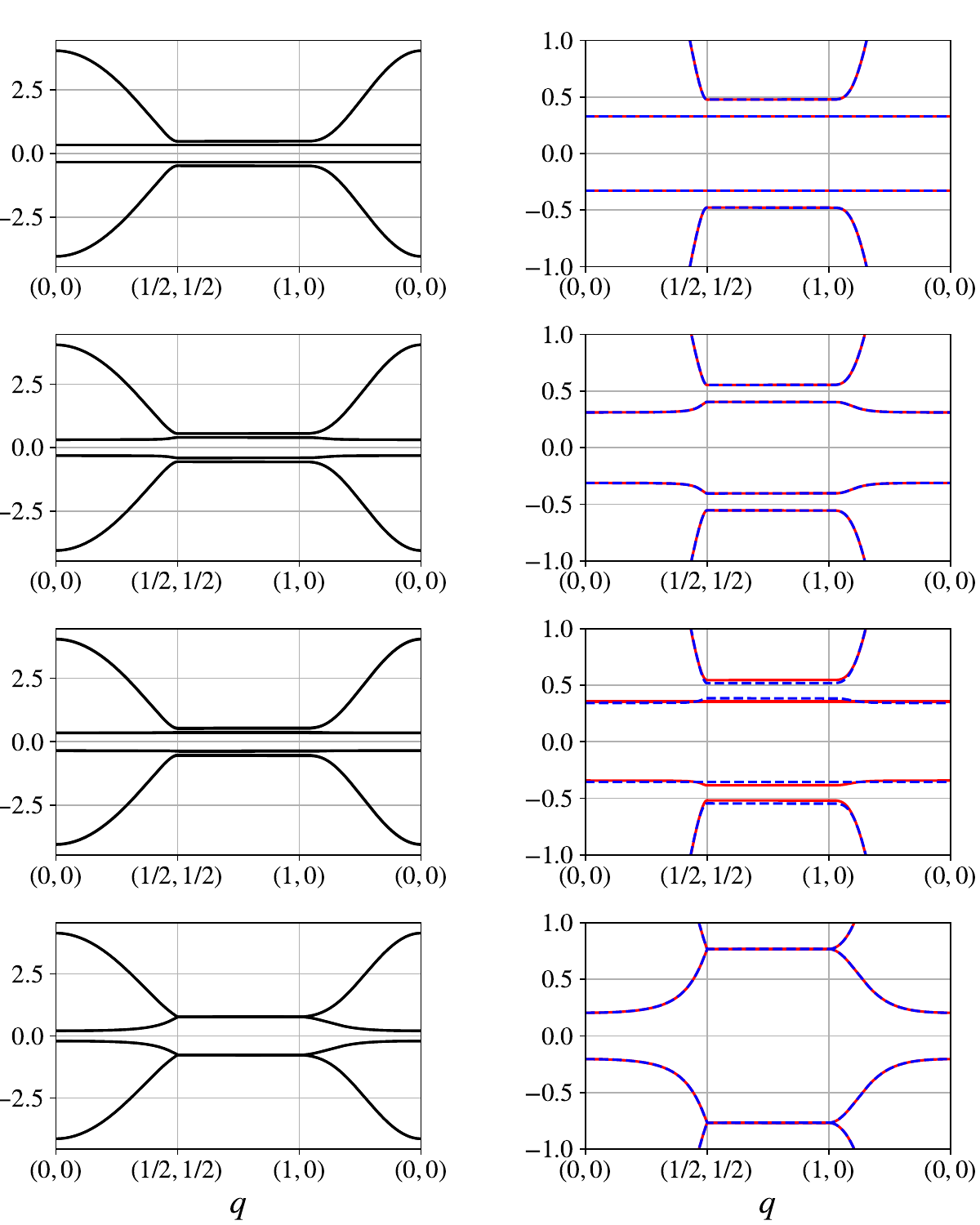}	
    \put(-1,98){(a)}
     \put(-3,85){\rotatebox{90}{AFM}}
    \put(-1,73){(b)}
    \put(-3,58){\rotatebox{90}{HF-AFM}}
    \put(-1,50){(c)}
    \put(-3,37){\rotatebox{90}{HW}}
    \put(-1,25){(d)}
    \put(-3,14){\rotatebox{90}{KI}}
    \end{overpic}
    \caption{Bands of the effective MFT Hamiltonian for the Kondo-Heisenberg model for $n_c=1$, with the rows corresponding to  different values of $J_K$ representing the different phase shown in Fig.~\ref{fig:MFT_delta=1}. Left: bands along a high-symmetry path. Right: Low-energy zoom of the same bands. In the HW phase, dashed blue (solid red) lines indicate bands originating from the unhybridized (hybridized) sublattice, respectively.}
    \label{fig:MFT_delta=1_bands}
\end{figure}

In this appendix we provide the evolution of the energy eigenvalues of the mean-field Hamiltonian in Eq.~\eqref{eq:MFT_Hamiltonian}, see Fig.~\ref{fig:MFT_delta=1_bands}. As discussed in the main text, we find four low-temperature phases as a function of the Kondo coupling $J_K$. At low $J_K$ in the AFM phase, the hybridization parameters vanish while the magnetization of the $c$ and $f$ electrons acquires a finite value, yielding an effectively decoupled system of $c$ and $f$ fermions. In this phase, the $f$-electron bands are completely flat, while the $c$-electron bands are dispersive and displaced by a value proportional to the $f$-electron magnetization, see Fig.~\ref{fig:MFT_delta=1_bands} (a). For higher values of $J_K$, the hybridization parameters acquire finite values, resulting in weakly dispersive heavy-fermion bands, see Fig.~\ref{fig:MFT_delta=1_bands}(b)-(d). As discussed in the main text, the energy bands can be classified through sublattice component, and consequently spin. In the right column of Fig.~\ref{fig:MFT_delta=1_bands} we illustrate the contribution of each sublattice (spin). We note that only in the HW phase, the bands from both sublattices are non-equivalent, reflecting the symmetry-breaking nature of this phase.


\section{Modulated Kondo coupling: $J_K^A\neq J_K^B$}
\label{app:delta_neq_1} 

For completeness, here we consider Kondo couplings which explicitly break the lattice translation symmetry, i.e., we choose 
$J_K^A\neq J_K^B$ in Eq.~\eqref{eq:H_2}. We parameterize $J_K^A=J_K$ and $J_K^B=J_K \delta$, such that $\delta\neq 1$ explicitly breaks the $[C_2\vert\vert \bm t ]$ symmetry which the HW phase would break spontaneously, i.e., $\delta\neq 1$ acts as a field conjugate to the HW order parameter. Related models have been considered before \cite{Benlagra_2011_inequivalent,jiang20} in the context of heavy-fermion materials containing multiple distinct Kondo ions per unit cell \cite{umeo03,goto09,prokofiev09,fukazawa20,xie24}. The Kondo modulation implies that any antiferromagnetic order with wavevector $Q=(\pi,\pi)$ is naturally accompanied by a uniform magnetization of the $c$ and $f$ sectors. 

\begin{figure}[tb]
    \centering
        \centering\begin{overpic}[width=\columnwidth]{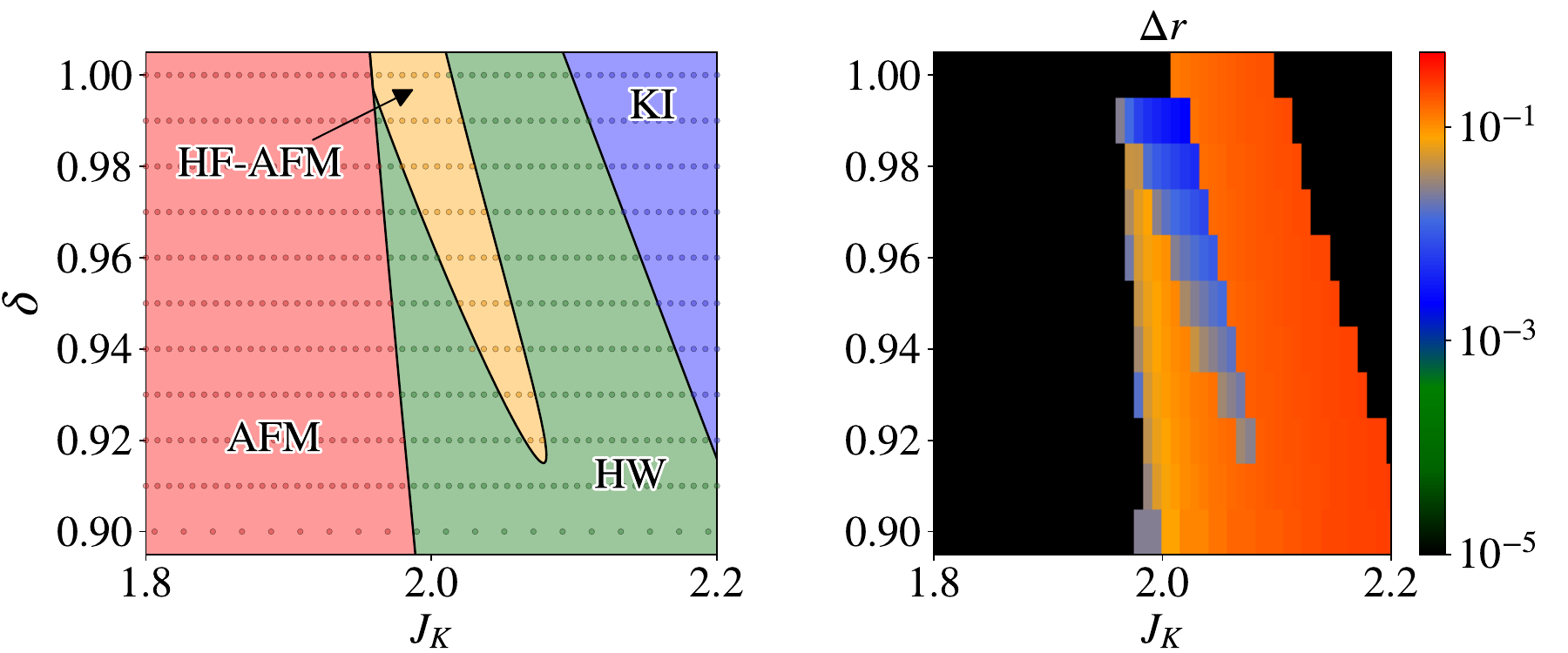}
    \put(2,42){(a)}
    \put(54,42){(b)}
    \end{overpic}
    \caption{(a) Zero-temperature MFT phase diagram for the sublattice-modulated Kondo-Heisenberg model as a function of the Kondo coupling $J_K$ and Kondo modulation parameter $\delta$, obtained for $n_c=1$ and $t'=0$. (b) Hybridization difference $\Delta r$; this is non-zero in the HF-AFM., HW, and KI phases, but tiny in the latter. 
    }
    \label{fig:phase_diagram_delta}
\end{figure}

The phase diagram as function of $J_K$ and $\delta$ is shown in Fig.~\ref{fig:phase_diagram_delta}. We continue to find four phases at the mean-field level, and we use the same labels as we used for the $\delta=1$ case in the main text. The phase boundaries shift to larger $J_K$ with decreasing $\delta$ simply because one of the sublattices now has a reduced Kondo coupling. As noted above, the AFM, HF-AFM, and HW phases are all ferrimagnetic, however, for $\delta$ close to unity their total magnetization vanishes at $T=0$ because the respective mean-field state is a band insulator at half-filling; for $\delta$ farther away from half-filling (or with finite $t'$ included) spin-split Fermi pockets develop.

For any $\delta\neq1$, both the states HF-AFM and HW have unequal hybridization parameters $r^A\neq r^B$; hence, their is no symmetry distinction between the HF-AFM and HW states at the mean-field level. Interestingly, HW is characterized by the hybridization on one sublattice being zero, whereas both $r^\nu$ are non-zero in HF-AFM. Figure~\ref{fig:phase_diagram_delta} shows that $\delta\neq 1$ tends to stabilize the mean-field solution where one sublattice is unhybridized; hence HW covers a significant portion of the phase diagram. We re-iterate that there is no spontaneous symmetry breaking apart from ferrimagnetism for any $\delta\neq 1$, however, since the HW phase is bounded by first-order transitions, these transitions can survive beyond mean-field also for $\delta\neq 1$ where they would be accompanied by jumps in the uniform and staggered magnetizations.

\bibliography{kondo}

@article{mentink94,
  title = {Magnetic Ordering and Frustration in Hexagonal {UNi$_4$B}},
  author = {Mentink, S. A. M. and Drost, A. and Nieuwenhuys, G. J. and Frikkee, E. and Menovsky, A. A. and Mydosh, J. A.},
  journal = {Phys. Rev. Lett.},
  volume = {73},
  issue = {7},
  pages = {1031},
  year = {1994},
  month = {Aug},
  publisher = {American Physical Society},
  doi = {10.1103/PhysRevLett.73.1031},
  url = {https://link.aps.org/doi/10.1103/PhysRevLett.73.1031}
}

@article{lacroix96,
  title = {Kondo Screening and Magnetic Ordering in Frustrated {UNi$_4$B}},
  author = {Lacroix, C. and Canals, B. and N\'u\~nez-Regueiro, M. D.},
  journal = {Phys. Rev. Lett.},
  volume = {77},
  issue = {25},
  pages = {5126},
  year = {1996},
  month = {Dec},
  publisher = {American Physical Society},
  doi = {10.1103/PhysRevLett.77.5126},
  url = {https://link.aps.org/doi/10.1103/PhysRevLett.77.5126}
}

@article{doenni96,
doi = {10.1088/0953-8984/8/50/043},
url = {https://doi.org/10.1088/0953-8984/8/50/043},
year = {1996},
month = {dec},
publisher = {},
volume = {8},
number = {50},
pages = {11213},
author = {A D\"onni and G Ehlers and H Maletta and P Fischer and H Kitazawa and M Zolliker},
title = {Geometrically frustrated magnetic structures of the heavy-fermion compound {CePdAl} studied by powder neutron diffraction},
journal = {J. Phys.: Condens. Matter}
}

@article{lucas17,
  title = {Entropy Evolution in the Magnetic Phases of Partially Frustrated {CePdAl}},
  author = {Lucas, S. and Grube, K. and Huang, C.-L. and Sakai, A. and Wunderlich, S. and Green, E. L. and Wosnitza, J. and Fritsch, V. and Gegenwart, P. and Stockert, O. and v. L\"ohneysen, H.},
  journal = {Phys. Rev. Lett.},
  volume = {118},
  issue = {10},
  pages = {107204},
  numpages = {5},
  year = {2017},
  month = {Mar},
  publisher = {American Physical Society},
  doi = {10.1103/PhysRevLett.118.107204},
  url = {https://link.aps.org/doi/10.1103/PhysRevLett.118.107204}
}

@article{lacroix97,
title = {Magnetic ordering in the frustrated {Kondo} lattice compound {CePdAl}},
journal = {Physica C},
volume = {282-287},
pages = {1885},
year = {1997},
issn = {0921-4534},
doi = {https://doi.org/10.1016/S0921-4534(97)01122-2},
url = {https://www.sciencedirect.com/science/article/pii/S0921453497011222},
author = {M.Dolore Núñez-Regueiro and C. Lacroix and B. Canals}
}

@article{ballou98,
title = {Geometric frustration in Rare Earth antiferromagnetic compounds},
journal = {J. Alloys Compd.},
volume = {275-277},
pages = {510-517},
year = {1998},
issn = {0925-8388},
doi = {https://doi.org/10.1016/S0925-8388(98)00382-X},
url = {https://www.sciencedirect.com/science/article/pii/S092583889800382X},
author = {Rafik Ballou}
}

@article{pepin08,
  title = {Multiscale fluctuations near a {Kondo} breakdown quantum critical point},
  author = {Paul, I. and P\'epin, C. and Norman, M. R.},
  journal = {Phys. Rev. B},
  volume = {78},
  issue = {3},
  pages = {035109},
  numpages = {16},
  year = {2008},
  month = {Jul},
  publisher = {American Physical Society},
  doi = {10.1103/PhysRevB.78.035109},
  url = {https://link.aps.org/doi/10.1103/PhysRevB.78.035109}
}

@article{motome10,
  title = {Partial {Kondo} Screening in Frustrated {Kondo} Lattice Systems},
  author = {Motome, Yukitoshi and Nakamikawa, Kyoya and Yamaji, Youhei and Udagawa, Masafumi},
  journal = {Phys. Rev. Lett.},
  volume = {105},
  issue = {3},
  pages = {036403},
  numpages = {4},
  year = {2010},
  month = {Jul},
  publisher = {American Physical Society},
  doi = {10.1103/PhysRevLett.105.036403},
  url = {https://link.aps.org/doi/10.1103/PhysRevLett.105.036403}
}

@article{Yukitoshi_2013_PRL,
  title = {Charge Order in a Two-Dimensional {Kondo} Lattice Model},
  author = {Misawa, Takahiro and Yoshitake, Junki and Motome, Yukitoshi},
  journal = {Phys. Rev. Lett.},
  volume = {110},
  issue = {24},
  pages = {246401},
  numpages = {5},
  year = {2013},
  month = {Jun},
  publisher = {American Physical Society},
  doi = {10.1103/PhysRevLett.110.246401},
  url = {https://link.aps.org/doi/10.1103/PhysRevLett.110.246401}
}

@article{dubi11,
  title = {Hybridization Wave as the ``Hidden Order'' in {${\mathrm{URu}}_{2}{\mathrm{Si}}_{2}$}},
  author = {Dubi, Yonatan and Balatsky, Alexander V.},
  journal = {Phys. Rev. Lett.},
  volume = {106},
  issue = {8},
  pages = {086401},
  numpages = {4},
  year = {2011},
  month = {Feb},
  publisher = {American Physical Society},
  doi = {10.1103/PhysRevLett.106.086401},
  url = {https://link.aps.org/doi/10.1103/PhysRevLett.106.086401}
}

@article{peters17,
  title = {Competition of striped magnetic order and partial {Kondo} screened state in the {Kondo} lattice model},
  author = {Peters, Robert and Kawakami, Norio},
  journal = {Phys. Rev. B},
  volume = {96},
  issue = {11},
  pages = {115158},
  numpages = {6},
  year = {2017},
  month = {Sep},
  publisher = {American Physical Society},
  doi = {10.1103/PhysRevB.96.115158},
  url = {https://link.aps.org/doi/10.1103/PhysRevB.96.115158}
}

@article{dash25,
  title = {Semiclassical approach to partial magnetic order in {Kondo} lattices},
  author = {Dash, Soumyaranjan and Kumar, Sanjeev},
  journal = {Phys. Rev. B},
  volume = {111},
  issue = {17},
  pages = {174443},
  numpages = {7},
  year = {2025},
  month = {May},
  publisher = {American Physical Society},
  doi = {10.1103/PhysRevB.111.174443},
  url = {https://link.aps.org/doi/10.1103/PhysRevB.111.174443}
}

@misc{yu26,
      title={Observation of {Kondo} hybridization wave in {UTe$_2$}}, 
      author={Yu, X. and Yu, S. and Wu, Z. and Eaton, A. G. and Cabala, A. and Valiska, M. and Li, J. and Zhou, R. and Yang, Y.-f. and Wang, Z. and Sun, P. and Wu, R.},
      year={2026},
      eprint={2603.10552},
      archivePrefix={arXiv},
      primaryClass={cond-mat.str-el},
      url={https://arxiv.org/abs/2603.10552}, 
}

@misc{consoli26,
      title={Heavy-fermion hybridization waves from Dirac spinons near a Kondo-breakdown quantum phase transition}, 
      author={Consoli, P. and Vojta, M. and Erten, O.},
      year={2026},
      eprint={2610.07146},
      archivePrefix={arXiv},
      url={https://arxiv.org/abs/2610.07146}, 
}

@article{doniach77,
title = {The {Kondo} lattice and weak antiferromagnetism},
journal = {Physica B+C},
volume = {91},
pages = {231},
year = {1977},
issn = {0378-4363},
doi = {https://doi.org/10.1016/0378-4363(77)90190-5},
url = {https://www.sciencedirect.com/science/article/pii/0378436377901905},
author = {S. Doniach}
}

@article{stewart_rmp,
  title = {Heavy-fermion systems},
  author = {Stewart, G. R.},
  journal = {Rev. Mod. Phys.},
  volume = {56},
  issue = {4},
  pages = {755--787},
  numpages = {0},
  year = {1984},
  month = {Oct},
  publisher = {American Physical Society},
  doi = {10.1103/RevModPhys.56.755},
  url = {https://link.aps.org/doi/10.1103/RevModPhys.56.755}
}

@article{hvl_rmp,
  title = {{Fermi}-liquid instabilities at magnetic quantum phase transitions},
  author = {L\"ohneysen, Hilbert v. and Rosch, Achim and Vojta, Matthias and W\"olfle, Peter},
  journal = {Rev. Mod. Phys.},
  volume = {79},
  issue = {3},
  pages = {1015},
  numpages = {0},
  year = {2007},
  month = {Aug},
  publisher = {American Physical Society},
  doi = {10.1103/RevModPhys.79.1015},
  url = {https://link.aps.org/doi/10.1103/RevModPhys.79.1015}
}

@article{wirth16,
    author={Wirth, S. and Steglich, F.}, 
    title={Exploring heavy fermions from macroscopic to microscopic length scales},
    journal = {Nat. Rev. Mater.}, 
    volume={1},
    pages={16051},
    year={2016},
    url={https://doi.org/10.1038/natrevmats.2016.51}
}

@article{coleman_die,
    title={How do {Fermi} liquids get heavy and die?},
    author={Coleman, P. and P\'epin, C. and Si, Q. and Ramazashvili, R.},
    journal={J. Phys.: Condens. Matter},
    year={2001},
    volume={13},
    pages={R723},
    doi={10.1088/0953-8984/13/35/202},
    url={https://doi.org/10.1088/0953-8984/13/35/202}
}

@article{si_global,
   author={Yamamoto, S.J. and Si, Q.},
   title={Global Phase Diagram of the {Kondo} Lattice: From Heavy Fermion Metals to {Kondo} Insulators},
   journal={J. Low Temp. Phys.},
   volume={161},
   pages={233},
   year={2010},
   doi={10.1007/s10909-010-0221-4},
   url = {https://doi.org/10.1007/s10909-010-0221-4}
}

@article{coleman_global,
    author={Coleman, P. and Nevidomskyy, A.H.},
    title={Frustration and the {Kondo} Effect in Heavy Fermion Materials},
   journal={J. Low Temp. Phys.},
   volume={161},
   pages={182},
   year={2010},
    doi={10.1007/s10909-010-0213-4},
    url={https://doi.org/10.1007/s10909-010-0213-4}
}

@article{vojta_global,
    author={Vojta, M.},
    title={Orbital-Selective {Mott} Transitions: {Heavy} Fermions and Beyond},
   journal={J. Low Temp. Phys.},
   volume={161},
   pages={203},
   year={2010},
    doi={10.1007/s10909-010-0213-4},
    url={https://doi.org/10.1007/s10909-010-0213-4}
}

@article{mathur98,
    author={Mathur, N. and Grosche, F. M. and Julian, S. and Walker, I.R. and Freye, D. M. and Haselwimmer, R. K. W. and Lonzarich, G. G.},
    title={Magnetically mediated superconductivity in heavy fermion compounds},
    journal={Nature (London)},
    vlume={394},
    pages={39},
    year={1998},
    doi={10.1038/27838},
    url={https://doi.org/10.1038/27838}
}

@article{pfleiderer09,
  title = {Superconducting phases of $f$-electron compounds},
  author = {Pfleiderer, Christian},
  journal = {Rev. Mod. Phys.},
  volume = {81},
  issue = {4},
  pages = {1551--1624},
  numpages = {0},
  year = {2009},
  month = {Nov},
  publisher = {American Physical Society},
  doi = {10.1103/RevModPhys.81.1551},
  url = {https://link.aps.org/doi/10.1103/RevModPhys.81.1551}
}

@article{senthil03,
  title = {Fractionalized {Fermi} Liquids},
  author = {Senthil, T. and Sachdev, Subir and Vojta, Matthias},
  journal = {Phys. Rev. Lett.},
  volume = {90},
  issue = {21},
  pages = {216403},
  numpages = {4},
  year = {2003},
  month = {May},
  publisher = {American Physical Society},
  doi = {10.1103/PhysRevLett.90.216403},
  url = {https://link.aps.org/doi/10.1103/PhysRevLett.90.216403}
}

@article{coleman22,
  title = {Solvable 3D {Kondo} Lattice Exhibiting Pair Density Wave, Odd-Frequency Pairing, and Order Fractionalization},
  author = {Coleman, Piers and Panigrahi, Aaditya and Tsvelik, Alexei},
  journal = {Phys. Rev. Lett.},
  volume = {129},
  issue = {17},
  pages = {177601},
  numpages = {6},
  year = {2022},
  month = {Oct},
  publisher = {American Physical Society},
  doi = {10.1103/PhysRevLett.129.177601},
  url = {https://link.aps.org/doi/10.1103/PhysRevLett.129.177601}
}

@article{bunney25,
  title = {Fractionalized Superconductivity Mediated by {Majorana} Fermions in the {Kitaev-Kondo} Lattice},
  author = {Bunney, Matthew and Seifert, Urban F. P. and Rachel, Stephan and Vojta, Matthias},
  journal = {Phys. Rev. Lett.},
  volume = {134},
  issue = {20},
  pages = {206602},
  numpages = {7},
  year = {2025},
  month = {May},
  publisher = {American Physical Society},
  doi = {10.1103/PhysRevLett.134.206602},
  url = {https://link.aps.org/doi/10.1103/PhysRevLett.134.206602}
}

@article{drechsler25,
  title = {Emergent Chiral Metal near a {Kondo} Breakdown Quantum Phase Transition},
  author = {Drechsler, Tom and Vojta, Matthias},
  journal = {Phys. Rev. Lett.},
  volume = {134},
  issue = {10},
  pages = {106503},
  numpages = {6},
  year = {2025},
  month = {Mar},
  publisher = {American Physical Society},
  doi = {10.1103/PhysRevLett.134.106503},
  url = {https://link.aps.org/doi/10.1103/PhysRevLett.134.106503}
}

@article{Zhao_altermagnetism2025,
  title = {Altermagnetism in heavy-fermion systems: Mean-field study on the {Kondo} lattice},
  author = {Zhao, Miaomiao and Yang, Wei-Wei and Guo, Xueming and Luo, Hong-Gang and Zhong, Yin},
  journal = {Phys. Rev. B},
  volume = {111},
  issue = {8},
  pages = {085145},
  numpages = {16},
  year = {2025},
  month = {Feb},
  publisher = {American Physical Society},
  doi = {10.1103/PhysRevB.111.085145},
  url = {https://link.aps.org/doi/10.1103/PhysRevB.111.085145}
}

@article{Li_MFT_square_2015,
doi = {10.1088/0953-8984/27/42/425601},
url = {https://doi.org/10.1088/0953-8984/27/42/425601},
year = {2015},
month = {oct},
publisher = {IOP Publishing},
volume = {27},
number = {42},
pages = {425601},
author = {Li, Huan and Liu, Yu and Zhang, Guang-Ming and Yu, Lu},
title = {Phase evolution of the two-dimensional {Kondo} lattice model near half-filling},
journal = {J. Phys.: Condens. Matter}
}

@article{Fabrizio_VMC_MFT_2013,
  title = {Variational {Monte} {Carlo} approach to the two-dimensional {Kondo} lattice model},
  author = {Asadzadeh, Mohammad Zhian and Becca, Federico and Fabrizio, Michele},
  journal = {Phys. Rev. B},
  volume = {87},
  issue = {20},
  pages = {205144},
  numpages = {7},
  year = {2013},
  month = {May},
  publisher = {American Physical Society},
  doi = {10.1103/PhysRevB.87.205144},
  url = {https://link.aps.org/doi/10.1103/PhysRevB.87.205144}
}

@article{Benlagra_2011_inequivalent,
  title = {Kondo lattices with inequivalent local moments: Competitive versus cooperative {Kondo} screening},
  author = {Benlagra, Adel and Fritz, Lars and Vojta, Matthias},
  journal = {Phys. Rev. B},
  volume = {84},
  issue = {7},
  pages = {075126},
  numpages = {13},
  year = {2011},
  month = {Aug},
  publisher = {American Physical Society},
  doi = {10.1103/PhysRevB.84.075126},
  url = {https://link.aps.org/doi/10.1103/PhysRevB.84.075126}
}

@article{Huang_PRB_2019_chain,
  title = {Charge density wave in a doped {Kondo} chain},
  author = {Huang, Yixuan and Sheng, D. N. and Ting, C. S.},
  journal = {Phys. Rev. B},
  volume = {99},
  issue = {19},
  pages = {195109},
  numpages = {5},
  year = {2019},
  month = {May},
  publisher = {American Physical Society},
  doi = {10.1103/PhysRevB.99.195109},
  url = {https://link.aps.org/doi/10.1103/PhysRevB.99.195109}
}

@article{Libor_PhysRevX_2022,
  title = {Emerging Research Landscape of Altermagnetism},
  author = {\ifmmode \check{S}\else \v{S}\fi{}mejkal, Libor and Sinova, Jairo and Jungwirth, Tomas},
  journal = {Phys. Rev. X},
  volume = {12},
  issue = {4},
  pages = {040501},
  numpages = {27},
  year = {2022},
  month = {Dec},
  publisher = {American Physical Society},
  doi = {10.1103/PhysRevX.12.040501},
  url = {https://link.aps.org/doi/10.1103/PhysRevX.12.040501}
}

@article{vojta08,
  title = {From itinerant to local-moment antiferromagnetism in {Kondo} lattices: Adiabatic continuity versus quantum phase transitions},
  author = {Vojta, Matthias},
  journal = {Phys. Rev. B},
  volume = {78},
  issue = {12},
  pages = {125109},
  numpages = {8},
  year = {2008},
  month = {Sep},
  publisher = {American Physical Society},
  doi = {10.1103/PhysRevB.78.125109},
  url = {https://link.aps.org/doi/10.1103/PhysRevB.78.125109}
}

@article{Assaad_QMC,
  title = {Quantum {Monte} {Carlo} Simulations of the Half-Filled Two-Dimensional {Kondo} Lattice Model},
  author = {Assaad, F. F.},
  journal = {Phys. Rev. Lett.},
  volume = {83},
  issue = {4},
  pages = {796--799},
  numpages = {0},
  year = {1999},
  month = {Jul},
  publisher = {American Physical Society},
  doi = {10.1103/PhysRevLett.83.796},
  url = {https://link.aps.org/doi/10.1103/PhysRevLett.83.796}
}

@article{Yu_2000,
  title = {Kondo singlet state coexisting with antiferromagnetic long-range order: A possible ground state for {Kondo} insulators},
  author = {Zhang, Guang-Ming and Yu, Lu},
  journal = {Phys. Rev. B},
  volume = {62},
  issue = {1},
  pages = {76--79},
  numpages = {0},
  year = {2000},
  month = {Jul},
  publisher = {American Physical Society},
  doi = {10.1103/PhysRevB.62.76},
  url = {https://link.aps.org/doi/10.1103/PhysRevB.62.76}
}

@article{Yu_2010,
  title = {Kondo screening coexisting with ferromagnetic order as a possible ground state for {Kondo} lattice systems},
  author = {Li, Guang-Bin and Zhang, Guang-Ming and Yu, Lu},
  journal = {Phys. Rev. B},
  volume = {81},
  issue = {9},
  pages = {094420},
  numpages = {6},
  year = {2010},
  month = {Mar},
  publisher = {American Physical Society},
  doi = {10.1103/PhysRevB.81.094420},
  url = {https://link.aps.org/doi/10.1103/PhysRevB.81.094420}
}

@article{xie24,
  title = {Complex magnetic phase diagram in {${\mathrm{Ce}}_{3}{\mathrm{Pd}}_{6}{\mathrm{Sb}}_{5}$} with a well-ordered superstructure},
  author = {Xie, W. and Gutmann, M. and Zhang, J. W. and Zheng, X. Y. and Shan, Z. Y. and Zhao, N. and Wu, L. S. and Shang, T. and Smidman, M. and Miao, P. and Takabatake, T. and Yuan, H. Q.},
  journal = {Phys. Rev. B},
  volume = {110},
  issue = {18},
  pages = {184422},
  numpages = {9},
  year = {2024},
  month = {Nov},
  publisher = {American Physical Society},
  doi = {10.1103/PhysRevB.110.184422},
  url = {https://link.aps.org/doi/10.1103/PhysRevB.110.184422}
}

@article{fukazawa20,
  title = {Successive magnetic transitions in the heavy-fermion superconductor {Ce$_{3}$PtIn$_{11}$} studied by $^{115}\mathrm{In}$ nuclear quadrupole resonance},
  author = {Fukazawa, Hideto and Kumeda, Kazuki and Shioda, Naoki and Lee, Yongsun and Kohori, Yoh and Sugimoto, Koudai and Das, Debarchan and B\l{}awat, Joanna and Kaczorowski, Dariusz},
  journal = {Phys. Rev. B},
  volume = {102},
  issue = {16},
  pages = {165124},
  numpages = {8},
  year = {2020},
  month = {Oct},
  publisher = {American Physical Society},
  doi = {10.1103/PhysRevB.102.165124},
  url = {https://link.aps.org/doi/10.1103/PhysRevB.102.165124}
}

@article{prokofiev09,
  title = {Crystal growth and composition-property relationship of {Ce$_{3}$Pd$_{20}$Si$_{6}$} single crystals},
  author = {Prokofiev, A. and Custers, J. and Kriegisch, M. and Laumann, S. and M\"uller, M. and Sassik, H. and Svagera, R. and Waas, M. and Neumaier, K. and Strydom, A. M. and Paschen, S.},
  journal = {Phys. Rev. B},
  volume = {80},
  issue = {23},
  pages = {235107},
  numpages = {8},
  year = {2009},
  month = {Dec},
  publisher = {American Physical Society},
  doi = {10.1103/PhysRevB.80.235107},
  url = {https://link.aps.org/doi/10.1103/PhysRevB.80.235107}
}

@article{goto09,
author = {Goto ,Terutaka and Watanabe ,Tomoyuki and Tsuduku ,Seiji and Kobayashi ,Haruki and Nemoto ,Yuichi and Yanagisawa ,Tatsuya and Akatsu ,Mitsuhiro and Ano ,Genki and Suzuki ,Osamu and Takeda ,Naoya and D{\"o}nni ,Andreas and Kitazawa ,Hideaki},
title = {Quadrupole Ordering in Clathrate Compound {Ce$_3$Pd$_{20}$Si$_6$}},
journal = {J. Phys. Soc. Jpn.},
volume = {78},
number = {2},
pages = {024716},
year = {2009},
doi = {10.1143/JPSJ.78.024716},
URL = {https://doi.org/10.1143/JPSJ.78.024716}
}

@article{umeo03,
  title = {Field-induced magnetic transition in the heavy-fermion antiferromagnet {${\mathrm{Ce}}_{7}{\mathrm{Ni}}_{3}$}},
  author = {Umeo, K. and Echizen, Y. and Jung, M. H. and Takabatake, T. and Sakakibara, T. and Terashima, T. and Terakura, C. and Pfleiderer, C. and Uhlarz, M. and L\"ohneysen, H. v.},
  journal = {Phys. Rev. B},
  volume = {67},
  issue = {14},
  pages = {144408},
  numpages = {6},
  year = {2003},
  month = {Apr},
  publisher = {American Physical Society},
  doi = {10.1103/PhysRevB.67.144408},
  url = {https://link.aps.org/doi/10.1103/PhysRevB.67.144408}
}

@article{jiang20,
  title = {Enhanced antiferromagnetic ordering tendency in the staggered periodic {Anderson} model},
  author = {Jiang, Mi},
  journal = {Phys. Rev. B},
  volume = {101},
  issue = {23},
  pages = {235124},
  numpages = {5},
  year = {2020},
  month = {Jun},
  publisher = {American Physical Society},
  doi = {10.1103/PhysRevB.101.235124},
  url = {https://link.aps.org/doi/10.1103/PhysRevB.101.235124}
}

@misc{zhong2026theorykondohybridizationwave,
      title={Theory of {Kondo} hybridization wave in {Kondo} lattice}, 
      author={Yin Zhong},
      year={2026},
      eprint={2609.08467},
      archivePrefix={arXiv},
      primaryClass={cond-mat.str-el},
      url={https://arxiv.org/abs/2609.08467}, 
}

@article{iglesias_PRB1997,
  title = {Revisited Doniach diagram: Influence of short-range antiferromagnetic correlations in the {Kondo} lattice},
  author = {Iglesias, J. R. and Lacroix, C. and Coqblin, B.},
  journal = {Phys. Rev. B},
  volume = {56},
  issue = {18},
  pages = {11820--11826},
  numpages = {0},
  year = {1997},
  month = {Nov},
  publisher = {American Physical Society},
  doi = {10.1103/PhysRevB.56.11820},
  url = {https://link.aps.org/doi/10.1103/PhysRevB.56.11820}
}

@article{Coqblin_PRB_2003,
  title = {Band-filling effects on {Kondo}-lattice properties},
  author = {Coqblin, B. and Lacroix, C. and Gusm{\~a}o, M. A. and Iglesias, J. R.},
  journal = {Phys. Rev. B},
  volume = {67},
  issue = {6},
  pages = {064417},
  numpages = {8},
  year = {2003},
  month = {Feb},
  publisher = {American Physical Society},
  doi = {10.1103/PhysRevB.67.064417},
  url = {https://link.aps.org/doi/10.1103/PhysRevB.67.064417}
}

@article{paul08,
  title = {Kondo Breakdown and Hybridization Fluctuations in the {Kondo-Heisenberg} Lattice},
  author = {Paul, I. and P{\'e}pin, C. and Norman, M. R.},
  journal = {Phys. Rev. Lett.},
  volume = {98},
  issue = {2},
  pages = {026402},
  numpages = {4},
  year = {2007},
  month = {Jan},
  publisher = {American Physical Society},
  doi = {10.1103/PhysRevLett.98.026402},
  url = {https://link.aps.org/doi/10.1103/PhysRevLett.98.026402}
}

@article{loss2011,
  title = {Absence of Spontaneous Magnetic Order of Lattice Spins Coupled to Itinerant Interacting Electrons in One and Two Dimensions},
  author = {Loss, Daniel and Pedrocchi, Fabio L. and Leggett, Anthony J.},
  journal = {Phys. Rev. Lett.},
  volume = {107},
  issue = {10},
  pages = {107201},
  numpages = {4},
  year = {2011},
  month = {Sep},
  publisher = {American Physical Society},
  doi = {10.1103/PhysRevLett.107.107201},
  url = {https://link.aps.org/doi/10.1103/PhysRevLett.107.107201}
}

@article{read83,
	author = {N. Read and D. M. Newns},
	title = "{On the solution of the Coqblin-Schreiffer Hamiltonian by the large-$N$ expansion technique}",
	journal = {J. Phys. C: Solid State Phys.},
	volume = {16},
	number = {17},
	pages = {3273},
	year = {1983},
	doi = {10.1088/0022-3719/16/17/014},
	url = {https://iopscience.iop.org/article/10.1088/0022-3719/16/17/014/meta}
}

@article{coleman83,
	title = "{$\frac{1}{N}$ expansion for the Kondo lattice}",
	author = {Coleman, Piers},
	journal = {Phys. Rev. B},
	volume = {28},
	issue = {9},
	pages = {5255--5262},
	numpages = {0},
	year = {1983},
	month = {Nov},
	publisher = {American Physical Society},
	doi = {10.1103/PhysRevB.28.5255},
	url = {https://link.aps.org/doi/10.1103/PhysRevB.28.5255}
}

@article{read84,
	title = "{Stability of the Kondo lattice in the large-$N$ limit}",
	author = {Read, N. and Newns, D. M. and Doniach, S.},
	journal = {Phys. Rev. B},
	volume = {30},
	issue = {7},
	pages = {3841--3844},
	numpages = {0},
	year = {1984},
	month = {Oct},
	publisher = {American Physical Society},
	doi = {10.1103/PhysRevB.30.3841},
	url = {https://link.aps.org/doi/10.1103/PhysRevB.30.3841}
}

\end{document}